\documentclass[10pt]{article}
\usepackage[a4paper,hmargin=0.82in,vmargin=0.79in,footskip=24pt]{geometry}
\usepackage[compact]{titlesec}
\usepackage{amsmath,amssymb,amsthm}
\usepackage{booktabs}
\usepackage{tikz}
\definecolor{inkblue}{RGB}{26,71,114}
\definecolor{inkrust}{RGB}{145,62,20}
\usepackage[T1]{fontenc}
\usepackage{lmodern}
\usepackage{microtype}
\usepackage{xurl}
\usepackage[hidelinks]{hyperref}
\hypersetup{
  pdftitle={Entropy Bounds and Exact Values for the Metric Dimension of Hypercubes},
  pdfauthor={Shmulik Cohen},
  pdfkeywords={metric dimension, hypercube, detecting matrix, coin weighing}
}

\theoremstyle{plain}
\newtheorem{theorem}{Theorem}[section]
\newtheorem{lemma}[theorem]{Lemma}
\newtheorem{corollary}[theorem]{Corollary}

\newcommand{\bits}{\{0,1\}}
\newcommand{\signs}{\{-1,+1\}}
\newcommand{\ternary}{\{-1,0,1\}}

\newcommand{\E}{\mathbb E}
\newcommand{\Prob}{\mathbb P}
\newcommand{\Z}{\mathbb Z}
\newcommand{\R}{\mathbb R}
\newcommand{\T}{\mathbb T}
\newcommand{\norm}[1]{\lVert #1\rVert_{S^{-1}}}
\DeclareMathOperator{\tr}{tr}

\title{Entropy Bounds and Exact Values\\for the Metric Dimension of Hypercubes}
\author{Shmulik Cohen\\\normalsize Tel Aviv University, Tel Aviv, Israel\\\normalsize\href{mailto:shmulikcohen@mail.tau.ac.il}{\texttt{shmulikcohen@mail.tau.ac.il}}}
\date{December 2026}

\begin{document}
\setlength{\abovedisplayskip}{7pt plus 2pt minus 2pt}
\setlength{\belowdisplayskip}{7pt plus 2pt minus 2pt}
\maketitle

\begin{abstract}
How many guesses, chosen in advance, identify a hidden binary string
if each guess reveals only the number of mismatches? We prove that the
metric dimension of the binary hypercube is at least
$2n/(\log_2 n+\log_2(\pi/8)+o(1))$. This reduces the denominator
constant in the parity-conditioned entropy bound by $\log_2 e$.
We prove that ten guesses are necessary and sufficient for 16, 17
and 18 bits, and give a new proof that the minimum is nine for 14 and 15 bits.

The central observation is that identification must preserve entropy
for every distribution of the hidden string. We choose its bits
sequentially, using the fixed guesses to concentrate the responses
while controlling the entropy lost at each step. A finite version
improves our Fourier lower bounds in 877 of the 1,006 dimensions
from 20 through 1,025. In dimension 1,025 the lower bound rises
from 211 to 215.

For the exact values we organize the search around a closest pair
of guesses up to complementation. This rules out nine guesses
for 16 bits. An explicit construction gives ten guesses for 18 bits.
\end{abstract}

\section{Introduction}\label{sec:intro}

For a hidden binary string of length $n$, a guess, or \emph{landmark},
reveals the number of positions in which the two strings differ. For example,
the landmark $0010$ does not distinguish $0111$ from
$1000$. Each differs from it in two positions. The landmark $0000$
distinguishes this pair, since the two distances are three and one,
respectively.

The minimum number of landmarks needed to distinguish every pair is
the \emph{metric dimension} of the binary hypercube $Q_n$, whose vertex set is $\bits^n$ and whose
graph distance is Hamming distance. More generally, for a connected
graph $G$ with distance $d$ and an ordered set of landmarks
$S=(v_1,\ldots,v_q)$, write
\[
 r_S(x)=(d(x,v_1),\ldots,d(x,v_q)).
\]
A pair of distinct vertices $x,y$ is \emph{unresolved} by $S$ if
$r_S(x)=r_S(y)$. The set $S$ \emph{resolves} $G$ if no pair is
unresolved. The metric dimension $\beta(G)$ is the minimum cardinality
of a resolving set. Slater \cite{slater1975} and Harary and Melter
\cite{harary1976} introduced this parameter independently.

In quantitative group testing, each test counts the defective items
in a pool \cite{wangQGT}. For fixed pools and arbitrary defective sets,
this is the weighing problem of Section~\ref{sec:weighing}. In noiseless
synchronous code-division multiple access (CDMA), each user sends a bit
using a signature. Decoding requires distinct bit strings to give
distinct sums of signals \cite{padCdma,kulhandjian}.

The connection with nonadaptive coin weighing gives the asymptotic
estimate $\beta(Q_n)=(2+o(1))n/\log_2 n$
\cite{erdosrenyi1963,lindstrom1964,sebotannier2004}.
For finite dimensions, constructions and computational searches
have provided upper bounds
\cite{cantormills1966,kratica2009,mladenovic2012,nikolic2017,hertz2020}.
Establishing optimality requires a corresponding lower bound.
The tables of Hertz \cite[Tables 1 and 2]{hertz2020} record
upper bounds of ten for $Q_{16}$ and $Q_{17}$ from Mladenovi\'c
et al.~\cite{mladenovic2012} and eleven for $Q_{18}$ from
Nikoli\'c et al.~\cite{nikolic2017}. Jung \cite[Sections 3 and 6]{jung} gave a
construction for $Q_{16}$ extending the nine landmarks for $Q_{15}$
in \cite{cohen}, and left open whether nine landmarks suffice
for $Q_{16}$.

\subsection{Main results}
\paragraph{Choosing the distribution of the hidden string.}
A successful set of landmarks preserves all the information in the
hidden string, whatever distribution we give it. The usual entropy
argument takes the bits to be independent and fair. We instead choose
a distribution tailored to the landmarks. For example, if earlier
bits have made many distances unusually large, we can favour a next
bit that brings them closer to their means. The difficulty is to
keep the input entropy high while concentrating the distance vectors.

The three bounds below have the same leading term. To compare them,
write $\beta(Q_n)\ge 2n/(\log_2 n+c+o(1))$. A smaller $c$ gives a
stronger lower bound.
\[
\begin{array}{lr}
 \text{Parity-conditioned entropy \eqref{entropy}} & c=\log_2(\pi e/8)\\
 \text{Fourier estimate (Theorem~\ref{binary})} & c=\log_2(\pi/4)\\
 \text{Sequential entropy (Theorem~\ref{sequential})} & c=\log_2(\pi/8)
\end{array}
\]
The sequential argument saves one further bit in the denominator
over our Fourier estimate. Appendix~\ref{app:pairedentropy} shows
that the paired entropy estimate of Pad et al.~\cite[Appendix~A]{padCdma}
gives the same constant as conditioning on parity.

\paragraph{Counting indistinguishable pairs.}
The Fourier argument bounds the probability that two independent
uniform strings have identical distance vectors. Any excess over
$2^{-n}$ implies a collision between distinct strings. This method
also counts such pairs and gives useful bounds in small dimensions.
Theorems~\ref{thm:common} and~\ref{thm:gram} delimit what one
application of Jensen's inequality in this integral can certify
when the sampling law is fixed in advance or chosen from pairwise
landmark distances. The sequential argument instead uses the
individual columns of the matrix of guesses.

\paragraph{Finite dimensions.}
The finite tests in Sections~\ref{sphere}--\ref{harmonic} improve
the integer bound from parity-conditioned entropy in $999$ of the
$1006$ dimensions from $20$ through $1025$. The finite sequential bound
(Theorem~\ref{spectral}) improves the resulting Fourier table in
$877$ dimensions, beginning at $n=72$. The gain is between one and
four landmarks. These counts compare the three tests in this paper.
For $Q_{29}$ the parity inequality \eqref{entropy} gives a lower bound
of twelve. The Fourier test rules out twelve, giving
$13\le\beta(Q_{29})\le15$.
Section~\ref{sec:comparison} gives both calculations, and
Appendix~\ref{app:certificates} gives the upper bound.

For this last example we show why the choice of measure matters.
On the grid of Section~\ref{sec:grid}, even the best fixed measure
falls short in Jensen's inequality. Choosing the measure after
observing the signs of the inner products between rows suffices.
Thus pairwise information can improve a finite bound even when it
cannot improve the asymptotic constant uniformly in a single Jensen step.

\paragraph{Counting pairs in subcubes.}
Fix any two coordinates of $Q_{18}$. For any nine landmarks,
our enumeration in dimension 16 guarantees an unresolved pair
differing in at most twelve of the remaining coordinates.
Changing any common bit of both vertices preserves the equality
of their distance vectors. Thus a single pattern of differences
gives many pairs, but it may recur for different choices of the
two fixed coordinates. We bound this overlap using a covering
number and obtain at least $768$ distinct unordered pairs
(Corollary~\ref{cover}).

\paragraph{Exact values.}
\begin{theorem}\label{thm:main}
The metric dimensions of the binary hypercubes in dimensions
14 through 18 are
\[
 \beta(Q_{14})=\beta(Q_{15})=9,\qquad
 \beta(Q_{16})=\beta(Q_{17})=\beta(Q_{18})=10.
\]
\end{theorem}
In a preliminary version of this work \cite{cohen}, we determined
the values for $Q_{14}$ and $Q_{15}$. They are recorded in OEIS
A303735 \cite{oeisA303735}. Here Lemma~\ref{fourteen} excludes
eight landmarks in $Q_{14}$ by a different enumeration. The exclusions
in dimensions 14 and 16 rely on exhaustive computations in Rust.
Appendix~\ref{app:replay} specifies which steps are formalized in Lean.

To see what changes, combine $\beta(Q_{15})=9$ with the constructions
listed by Hertz \cite[Tables 1 and 2]{hertz2020}. These give
\[
 9\le\beta(Q_{16})\le\beta(Q_{17})\le10,\qquad
 9\le\beta(Q_{18})\le11.
\]
Indeed, fixing the last bit to zero makes its contribution to every
distance known, so deleting that coordinate preserves resolution.
We raise the lower bound at dimension 16 to ten and reduce the upper
bound at dimension 18 to ten. The same argument now gives
\[
 10\le\beta(Q_{16})\le\beta(Q_{17})\le\beta(Q_{18})\le10.
\]

\paragraph{Constructions.}
The constructions use matrices whose column subset sums are all
distinct. We call such matrices \emph{detecting}. A landmark gives
a row of signs, a weighing gives a binary row, and half the difference
of two sign rows gives a ternary row. Passing between
these representations yields the exact weighing numbers for 15 through
17 coins (Corollary~\ref{coin}) and the upper bounds
$\beta(Q_{22})\le12$ and $\beta(Q_{27})\le14$ (Theorem~\ref{seeds}).
Appendix~\ref{app:paired} classifies the thirty extremal five-row
ternary detectors up to signed row and column permutations and proves
the obstruction to extending the paired construction.

\subsection{Outline of the proofs}
\paragraph{Sequential entropy.}
Each column records the guesses at one position. When choosing the
next bit, we take account of which directions the remaining columns
can still correct. This leads to a sum of quadratic costs that we
can evaluate by a determinant identity. Only the probability law
used in the proof is sequential. All guesses remain fixed.

\paragraph{Fourier bounds.}
In the Fourier integral each coordinate contributes a factor between
zero and one. A single small factor can make the product small.
Near the origin all factors are close to one, but this region
occupies little volume. We therefore sample more often where the
product is large and account for the volume of the region sampled.
The gain must outweigh the cost of concentrating the measure.
In odd dimensions the correlations between landmarks tell us which
directions to favour.

\paragraph{Exact values.}
Replacing a landmark $v$ by its complement changes $d(x,v)$ to
$n-d(x,v)$ and hence preserves resolution. Among the nine landmarks
of a putative resolving set for $Q_{16}$, choose two at minimum
distance $d$ under this operation. Partition the coordinates into
the $16-d$ positions where they agree and the $d$ positions where
they disagree.

\begin{figure}[ht]
\centering
\begin{tikzpicture}[x=.43cm,y=.46cm,font=\small]
 \fill[inkblue!7] (-.5,-.5) rectangle (12.5,2.5);
 \fill[inkrust!11] (12.85,-.5) rectangle (15.85,2.5);
 \node[inkblue] at (6,3.05) {Agree on 13 positions};
 \node[inkrust] at (14.35,3.05) {Differ on 3};
 \node[anchor=east] at (-.65,2) {Landmark $v_1$};
 \node[anchor=east] at (-.65,1) {Landmark $v_2$};
 \node[anchor=east] at (-.65,0) {Unknown $x$};
 \foreach \i in {0,...,12}{
   \node at (\i,2) {0}; \node at (\i,1) {0};
 }
 \foreach \i in {1,4,7,11}
   \node[circle,fill=inkblue,text=white,inner sep=1.25pt] at (\i,0) {1};
 \foreach \i in {0,2,3,5,6,8,9,10,12} \node at (\i,0) {0};
 \foreach \i in {13.35,14.35,15.35}{
    \node at (\i,2) {0}; \node at (\i,1) {1};
 }
 \node at (13.35,0) {0}; \node at (15.35,0) {0};
 \node[circle,fill=inkrust,text=white,inner sep=1.25pt] at (14.35,0) {1};
 \node[anchor=west] at (16.2,2) {$r_1=4+1=5$};
 \node[anchor=west] at (16.2,1) {$r_2=4+2=6$};
 \node[inkblue] at (6,-1.05) {$a=4$};
 \node[inkrust] at (14.35,-1.05) {$b=1$};
\end{tikzpicture}
\caption{The circled bits differ from $v_1$. In the second block the
two landmarks are complements, so the distances there sum to three.}
\label{fig:split}
\end{figure}
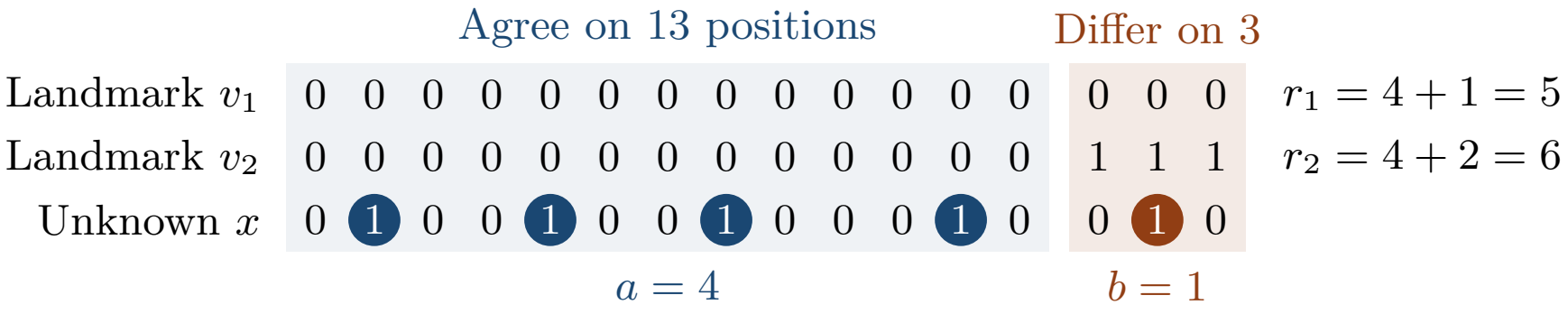

If a vertex differs from the first landmark in $a$ and $b$ positions
of these two blocks, respectively, its distances from the chosen
landmarks are
\[
 r_1=a+b,\qquad r_2=a+d-b.
\]
Adding the distances gives $2a+d$, so both $a$ and $b$ are known.
Figure~\ref{fig:split} illustrates this recovery. Two vertices that
remain indistinguishable must have the same mismatch counts in
each block separately.

The minimum distance determines which search to use. For $d\le6$, the
two landmarks coincide on at least ten coordinates. We enumerate
the possible restrictions to this agreement block. Lemma~\ref{extend}
characterizes their extensions by differences of equal-size subset sums.
For $d\ge7$,
\emph{every} pair is far apart even after complementation. Parity
then forces five landmarks to be pairwise at distance eight. Walsh inversion gives
three equivalence classes for these five rows. We extend each to
six rows and use a graph search to test the last three rows jointly.

Section~\ref{sec:exact} completes the proof of Theorem~\ref{thm:main}
and counts unresolved pairs by the positions at which they differ.
Section~\ref{sec:fourier} derives the Fourier and sequential entropy
bounds. Section~\ref{sec:finite} develops the finite Fourier estimates,
which also count unresolved pairs.
Section~\ref{upper} constructs resolving sets from ternary matrices.

\section{Detecting matrices and collision counts}\label{sec:reduction}
\subsection{The sign representation}

Represent a landmark $v$ by the row $\mathbf1-2v$, replacing a
zero by $+1$ and a one by $-1$. The resulting $q\times n$ matrix
$W$ has one row per landmark and one column per coordinate. For a
binary vector $x$, the product $Wx$ is the sum of the columns indexed
by the nonzero coordinates of $x$. Thus $W$ is detecting if and only
if $x\mapsto Wx$ is injective on $\bits^n$.

Binary, sign and ternary matrices have entries in $\bits$, $\signs$
and $\ternary$, respectively. In each case we use binary inputs and take sums over the integers.
We call a detecting matrix a \emph{detector}.

For instance, the landmark $0010$ gives the sign row $(1,1,-1,1)$.
Its distance from $x$ is $x_1+x_2+(1-x_3)+x_4$. The constant
term cancels when two distances from this landmark are subtracted.

We recall the sign criterion of Beardon \cite[Theorem 2.2]{beardon},
in the form given by Laird et al.\ \cite[Corollary 2.3]{laird}.

\begin{lemma}\label{lem:equivalence}
The cube $Q_n$ can be resolved with at most $q$ landmarks if and only
if a detecting $W\in\signs^{q\times n}$ exists. Detection is equivalent
to the absence of a nonzero $z\in\ternary^n$ with $Wz=0$.
\end{lemma}
\begin{proof}
For each landmark $v_i$, take row $W_i=\mathbf1-2v_i$, where
$\mathbf1$ denotes a vector of ones. As in the example above,
\[
 d(x,v_i)-d(y,v_i)=W_i(x-y).
\]
Every ternary vector $z$ is a difference $x-y$ of binary vectors.
Put ones in $x$ where $z$ is positive and in $y$ where $z$ is
negative, and zeros elsewhere. Thus two
different vertices have the same distances exactly when their subsets
have the same sum. Every sign row comes from a landmark, and rows
may be repeated or duplicates discarded.
\end{proof}

We call a nonzero vector $z\in\ternary^n$ with $Wz=0$ a
\emph{relation}. Its \emph{support} is the set of positions where
$z$ is nonzero. If $z=x-y$, its support size is exactly the distance
between the two vertices. For example, a relation
$w_1+w_4=w_2+w_3$ among columns $w_j$ of $W$ implies that the
strings $1001$ and $0110$, extended by the same bits in all remaining
positions, have identical distance vectors.

Permuting rows or columns, or changing the sign of any row or column,
preserves the existence and support sizes of relations. In particular
we can negate columns to make the first row all $+1$. Its entry in
a subset sum now counts the selected columns. Thus any two subsets
with the same sum must have the same size. Two identical columns
would already give equal sums of one column each.

\subsection{Counting unresolved pairs}\label{sec:count}
We call an unresolved unordered pair a \emph{collision}.
The number $C(W)$ of collisions for a sign
matrix $W$ is a familiar search objective \cite{hertz2020}. Here we
seek a lower bound that holds for every choice of landmarks.

\paragraph{Contribution of a relation.}
Suppose $W$ has $n$ columns and a relation $z$ has support size $s$.
In any solution of $x-y=z$, the two bits at each of the $s$ positions
are forced. At each remaining position the bits must agree, but can
both be zero or both be one. Hence this single relation accounts for
$2^{n-s}$ collisions. For instance, a relation on twelve columns
of a sixteen-column matrix gives $2^4=16$ pairs.

Negating $z$ interchanges $x$ and $y$, so we count each relation
up to sign. Different relations up to sign give disjoint sets of pairs.
Thus
\[
 C(W)=\sum_{\substack{0\ne z\in\ternary^n,\,Wz=0\\
                       \text{one representative per }\{z,-z\}}}
           2^{n-|\operatorname{supp}z|}.
\]
The shortest relation gives the smallest distance between two
indistinguishable vertices. Both this distance and $C(W)$ are
unchanged by the symmetries used in the proof.

\subsection{Binary weighing schemes and upper bounds}\label{sec:weighing}
To construct the landmarks for $Q_{18}$ we first solve a problem
on seventeen bits. Instead of counting mismatches with a landmark,
we count the ones in a chosen subset of positions. This is precisely
what a weighing measures.

In the nonadaptive coin-weighing problem, each of $n$ coins has one
of two known weights. The subsets of coins to be weighed are fixed
before the outcomes are observed.
Let $x_j=1$ for a heavy coin and $x_j=0$ for a light one. After
subtracting the weight of the same number of light coins and dividing
by the weight difference, each weighing reports the number of heavy
coins on the scale. Thus the results are $Bx$, where $B_{ij}=1$ if
weighing $i$ includes coin $j$ and $B_{ij}=0$ otherwise.

Write $M(n)$ for the fewest weighings needed to recover $x$, and
$D(k)$ for the most coins that can be handled in $k$ weighings.
Equivalently, $D(k)$ is the largest size of a set of binary columns of
length $k$ with distinct subset sums. Such a set is called
\emph{dissociated}. Hence $M(n)\le k$ exactly when $D(k)\ge n$.

McKay's catalogue \cite{mckaydata} gives $D(7)=12$. McKay also
reported sets of size 14 in eight rows and size 16 in nine
rows \cite{mckayanswer}. In particular $M(14)=8$ was known.
Lu and Ye \cite[Theorem 3.4 and Table 2]{luye2022} also give
$M(14)\le8$ and $M(16)\le9$. The next lemma explains how these
bounds give nine landmarks in $Q_{15}$ and ten in $Q_{17}$.

\begin{lemma}[Binary-to-sign augmentation {\cite[Theorem 7, equation (8)]{mow}}]\label{augment}
A detecting binary matrix with $k$ rows and $n$ columns gives a
detecting sign matrix with $k+1$ rows and $n+1$ columns.
\end{lemma}
\begin{proof}
Let $B$ be the given binary matrix. For the extra bit $t$ and the original input $x$, the matrix
\[
  \begin{pmatrix} 1 & \mathbf1^\top\\ \mathbf1 & 1-2B\end{pmatrix}
\]
returns $s=t+|x|$ and $s\mathbf1-2Bx$, where $|x|$ counts the ones in $x$.
Subtracting the last $k$ outputs from $s\mathbf1$ and dividing by
two recovers the weighing results $Bx$. These determine $x$, and
the remaining bit is $t=s-|x|$.
\end{proof}

Each row below describes one weighing. A one means that the coin
is on the scale. We denote the matrix on
the right by $B_{17}$.
\begin{center}
\begin{tabular}{cc}
$8\times14$ & $9\times17$\\[2pt]
\texttt{01101100111110} & \texttt{10100010010011111}\\
\texttt{01011011111100} & \texttt{11100101001100101}\\
\texttt{10010001110111} & \texttt{00010110101110011}\\
\texttt{00111100101001} & \texttt{01101011000111000}\\
\texttt{11100011110010} & \texttt{11010101110111100}\\
\texttt{01100010010101} & \texttt{11011110000000110}\\
\texttt{00010111011011} & \texttt{00111101100000111}\\
\texttt{10001010010011} & \texttt{01001001011011111}\\
 & \texttt{10111100111011000}\\
\end{tabular}
\end{center}
Direct enumeration gives $16\,384$ and $131\,072$ different sums.
Lemma~\ref{augment} gives nine landmarks in $Q_{15}$ and ten
in $Q_{18}$. Deleting columns gives the other three upper bounds.

Appendix~\ref{app:certificates} gives the ten landmarks explicitly
and a second check of $B_{17}$ using a nonsingular minor.

\section{Exact metric dimensions through dimension 18}\label{sec:exact}
\subsection{Decomposition with respect to a closest pair}\label{sec:split}
We now prove that nine landmarks cannot resolve $Q_{16}$. The
corresponding statement for eight landmarks in $Q_{14}$ will arise
as a subproblem.

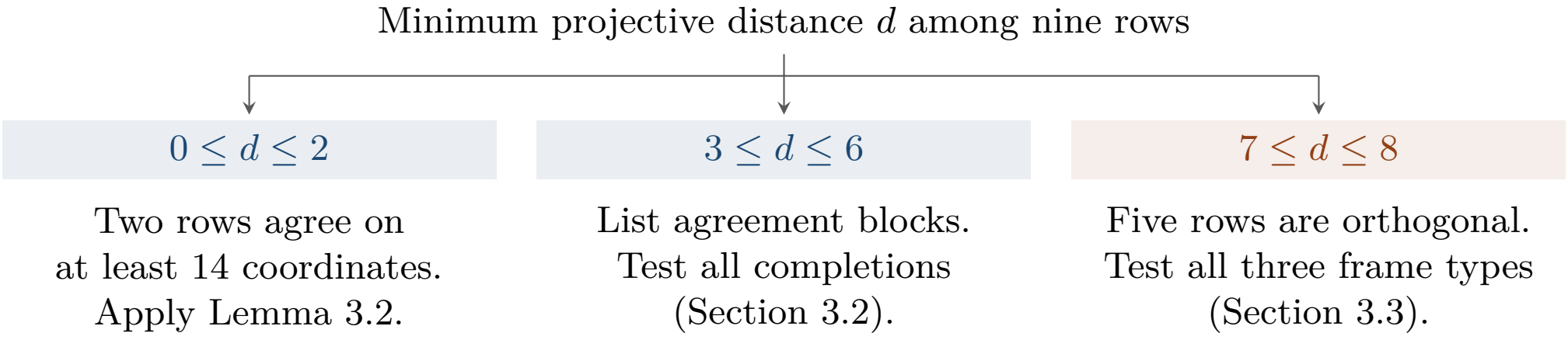
\begin{figure}[ht]
\centering
\begin{tikzpicture}[x=1cm,y=1cm,font=\small,>=stealth]
 \node (top) at (0,0) {Minimum projective distance $d$ among nine rows};
 \draw[black!65] (top.south) -- (0,-.45) (-4.55,-.45) -- (4.55,-.45);
 \foreach \x/\case/\clr in {-4.55/{0\le d\le2}/inkblue,0/{3\le d\le6}/inkblue,4.55/{7\le d\le8}/inkrust}{
   \draw[->,black!65] (\x,-.45) -- (\x,-.78);
   \node[fill=\clr!9,text=\clr,minimum width=4.2cm] at (\x,-1.08) {$\case$};
 }
 \node[align=center] at (-4.55,-2.10) {Two rows agree on\\at least 14 coordinates.\\Apply Lemma~\ref{fourteen}.};
 \node[align=center] at (0,-2.10) {List agreement blocks.\\Test all completions\\(Section~\ref{sec:bases}).};
 \node[align=center] at (4.55,-2.10) {Five rows are orthogonal.\\Test all three frame types\\(Section~\ref{sec:far}).};
\end{tikzpicture}
\caption{The three cases for $Q_{16}$ after complementing one of the
two closest rows if necessary. Each frame consists of five mutually
orthogonal rows.}
\label{fig:cases}
\end{figure}

\paragraph{Normalization.}
A row and its negative represent complementary landmarks. For two
rows at Hamming distance $r$, the smallest distance we can obtain
by negating either row is $\min(r,16-r)$. We call this the
\emph{projective distance}. Let $d$ be its minimum over the 36 pairs
of rows. Thus $0\le d\le8$. Figure~\ref{fig:cases} shows how
this single number determines which exclusion argument applies.

Choose a pair attaining $d$. Negate one row if needed so that the
two disagree in precisely $d$ positions. By negating and permuting
columns we can make the first row positive and put all agreements
first. With $m=16-d$, the sign matrix now has the form
\[
 W=\begin{pmatrix}
 \mathbf1_m & \mathbf1_d\\
 \mathbf1_m & -\mathbf1_d\\
 1-2A & 1-2B
 \end{pmatrix},
 \qquad A\in\bits^{7\times m},\quad B\in\bits^{7\times d}.
\]
The \emph{agreement block} $A$ and \emph{disagreement block} $B$
record the other seven landmarks on these two sets of coordinates.
For the underlying symmetries see Miller \cite[slides 11 and 19]{miller}.

\paragraph{Balanced differences.}
A vector is \emph{balanced} if its entries sum to zero. For instance,
$(1,0,-1)$ is balanced and represents the difference between choosing
the first column and choosing the third. For any matrix $C$ with $k$
columns, write
\[
 \Delta(C)=\{Cz:z\in\ternary^k,\ \mathbf1^\top z=0\}.
\]
These are exactly the differences between sums of equally many
columns. A nonzero balanced $z$ with $Cz=0$ is a \emph{balanced
relation}. It means that two distinct subsets of the same size have
the same sum.

Since the first two landmarks determine the number of ones in
each block, a collision requires balanced differences in the two
blocks that cancel each other.
Peng and Wu \cite[Section~9]{pengWu} use a related difference test
to add one question at a time in Hamming graphs, whereas here the
closest pair fixes the two blocks and forces balance in each.

\begin{lemma}\label{extend}
The displayed matrix $W$ is detecting if and only if both conditions hold.
\begin{enumerate}
\item The agreement block $A$ has no balanced relation.
\item For every nonzero balanced $z\in\ternary^d$, the difference
      $Bz$ lies outside $\Delta(A)$.
\end{enumerate}
\end{lemma}
\begin{proof}
Write a possible relation in the two blocks as $(x,z)$. The first
two rows require
\[
 \mathbf1^\top x+\mathbf1^\top z=0,\qquad
 \mathbf1^\top x-\mathbf1^\top z=0 .
\]
Adding and subtracting shows that $x$ and $z$ are each balanced.
The remaining seven rows then require $Ax+Bz=0$.
If $z=0$, a nonzero $x$ satisfies these equations exactly when
$A$ has a balanced relation.
If $z\ne0$, a suitable $x$ exists exactly when $-Bz\in\Delta(A)$.
Since negating $x$ negates $Ax$, this is equivalent to
$Bz\in\Delta(A)$.
\end{proof}

The first condition is independent of $B$. It therefore suffices to
enumerate matrices $A$ without balanced relations and to test the
second condition for each proposed extension. For example, if $d=3$,
every nonzero balanced $z$ has one positive and one negative entry.
The second condition then requires precisely that each difference
of two distinct columns of $B$ lie outside $\Delta(A)$.

\paragraph{The extension graph.}
For a fixed $A$, make a graph whose vertices are the $2^7=128$
possible binary columns. Join two distinct columns $u,v$ if
$u-v\notin\Delta(A)$. Since $0\in\Delta(A)$, no column of $B$ can
repeat. Its columns must form a \emph{clique}, a set of vertices
in which every two are joined. Clique extension also occurs in the
generation of partial Hadamard matrices \cite{alvarez}.

For $d\le6$ we can list every possible balanced comparison. After
cancelling columns shared by both sides, we must test the following
partitions of the remaining positions in $B$.
\begin{center}
\begin{tabular}{ccc}
\toprule
Positions used & Comparison & Partitions per choice of positions\\
\midrule
2 & One column against one & 1\\
4 & Two columns against two & 3\\
6 & Three columns against three & 10\\
\bottomrule
\end{tabular}
\end{center}
The graph tests the first line. In the other two lines we subtract
the sums on the two sides and check that the result lies outside
$\Delta(A)$. We can ignore the order of the two sides because
$\Delta(A)$ is closed under negation.

\paragraph{A necessary condition on row weights.}
Suppose a row has $x$ ones in $A$ and $y$ ones in $B$. Its distances
from the two chosen rows are $x+y$ and $x+d-y$. Both must lie in
$[d,16-d]=[d,m]$ by the choice of $d$. Combining these four inequalities
gives
\[
 d-s\le y\le s,\qquad s=\min(x,m-x).
\]
A row with $2s<d$ thus excludes $A$ before the extension graph
is constructed.

\subsection{Enumeration for \texorpdfstring{$d\le6$}{d at most six}}\label{sec:bases}
For each $d\le6$ we enumerate the possible agreement blocks $A$
up to symmetry, then test all ways of completing them with $B$.
We discard a candidate on the basis of a relation only if the
relation uses at most twelve columns. This leaves more candidates
to check, but each such rejection now supplies a pair of vertices
at distance at most twelve (Section~\ref{sec:collisions}).

\paragraph{Canonical representatives of the agreement blocks.}
A block $A$ has no balanced relation precisely when the sign matrix
with first row all $+1$ and remaining rows $1-2A$ is detecting.
We keep that first row fixed. Permuting any of the other seven rows
or complementing them preserves the problem if we do the same in
$B$. A row complement simply negates that component of a balanced
difference.

Read each seven-bit column as an integer from 0 to 127. Mappings
obtained by permuting the seven bit positions and flipping the same
chosen bits in every column form a group. All images of a list under
this group, sorted into increasing order, form its \emph{orbit}.
We keep only the lexicographically first list in each orbit, called
its \emph{canonical representative}. This is the orderly generation
method used in the preliminary version \cite{cohen} and by Jung
\cite[Section 5]{jung} for the five-row example.

Every nonempty canonical list starts with zero. We can choose any one
column and flip the bit positions where it has a one, applying
these flips to every column. Moreover, its first $k$ columns must
themselves be canonical. If a symmetry made these $k$ columns
lexicographically smaller, applying it to the whole list and sorting
could only move smaller elements into the first $k$ positions.
The full list would therefore become smaller too. We may stop
extending a list as soon as it fails this test or has a balanced
relation.

\paragraph{The four-column test.}
To test whether a list is the least in its orbit, we first ask
whether a symmetry can make its first four entries smaller.
The program \texttt{all.rs} classifies four-column sets containing
zero. For each unmarked set $F$ in increasing order, it marks every
image containing zero and stores the inverse maps to $F$. Choosing
which column becomes zero and permuting the seven bits gives 203
orbits before testing for balanced relations.

For a longer list whose first four columns form $F$, take any four
columns $T$ from the list. Map one of them to zero and look up
the least image of $T$. If that image precedes $F$, reject the list.
If it equals $F$, apply all the stored maps taking $T$ to $F$ and
check whether any reduces the full list. This suffices because the
first four columns of any smaller image come from some such $T$.
On appending a column, we look up only the four-element sets containing
it and retest the previously retained maps on the longer list.

\paragraph{Exclusion of balanced relations.}
Append a leading one to each column of $A$. The extra entry enforces
balance. A new column $v$ creates a relation precisely when $(1,v)$
is a sum of earlier augmented columns with coefficients in
$\{-1,0,1\}$. Indeed, we can give the new column coefficient $-1$
by negating the relation if necessary. The program tabulates all
such sums of the first eight columns and tries the coefficients of
the remaining columns by recursion. For shorter lists it uses recursion
alone.

\paragraph{Extension tests with bounded support.}
The test in Lemma~\ref{extend} considers all balanced differences.
To obtain the stronger conclusion, \texttt{split.rs} uses only
\[
 \Delta_j(A)=\{Ax:x\in\ternary^m,\ \mathbf1^\top x=0,\
                  |\operatorname{supp}x|\le j\}.
\]
If we compare two columns of $B$, we look for a cancelling difference
in $\Delta_{10}(A)$. For four or six columns we use $\Delta_8(A)$ or
$\Delta_6(A)$, respectively. In each case the two supports together
use at most twelve columns.

This restriction can leave \emph{extra} edges in the graph. A pair
that could be cancelled only by using twelve columns of $A$, for
example, now passes the pair test. Thus every genuine detector still
survives these tests. If no candidate survives, we have also proved
that a short relation suffices in every case.

\paragraph{Edge generation.}
A difference of two binary columns belongs to $\ternary^7$.
We enumerate disjoint subsets of equally many columns of $A$, up
to interchange, to find the vectors in $\Delta_{10}(A)\cap\ternary^7$.
For each missing vector we generate the pairs $u,v$ having that
difference. An entry $+1$ forces $(u_i,v_i)=(1,0)$, an entry $-1$
forces $(0,1)$, and a zero allows $(0,0)$ or $(1,1)$.

We build a clique in decreasing order of column labels. Each new
column must be adjacent to every column already chosen. Interchanging
the first two rows of $W$ and making the first row positive again
leaves $A$ fixed and replaces each label $b$ of $B$ by $127-b$.
Thus we need only consider cliques whose smallest and largest labels
sum to at least 127. For each candidate we check all row distances
and the remaining comparisons on four and six columns.

\paragraph{Enumeration results.}
A completion would give nine rows passing every test so far.
The last column shows that no agreement block admits such a completion.
The table counts agreement blocks before and after the row test
in Section~\ref{sec:split}. Each completion test uses the support limit
described above.
\begin{center}
\begin{tabular}{rrrrr}
\toprule
$d$ & $m$ & Canonical blocks $A$ & After row test & Completions\\
\midrule
$0,1,2$ & $\ge14$ & 0 & 0 & 0\\
3 & 13 & 15\,286 & 15\,286 & 0\\
4 & 12 & 21\,696\,736 & 21\,696\,736 & 0\\
5 & 11 & 160\,623\,367 & 136\,104\,395 & 0\\
6 & 10 & 87\,294\,093 & 51\,553\,639 & 0\\
\bottomrule
\end{tabular}
\end{center}
The row for $d=3$ also settles $d\le2$. In that range the agreement
block has at least fourteen columns. We show that none of the
$15\,286$ possible thirteen-column blocks can accept a fourteenth
column without creating a balanced relation.

\begin{lemma}\label{fourteen}
Every $8\times14$ sign matrix has a relation on at most twelve columns.
\end{lemma}
\begin{proof}
Normalize the first row to be positive and write the remaining
seven rows as $1-2A$. We seek a balanced relation among the columns
of $A$. If the first thirteen admit a nonzero balanced relation, its even
support has size at most twelve. Otherwise the first thirteen form one
of the $15\,286$ canonical blocks in the table, up to the stated
symmetries. This count precedes the row test and is independent of $d$.
For each representative and each of the
128 possible remaining columns $v$, the search finds disjoint
sets of indices $P,N\subseteq\{1,\ldots,13\}$ such that, writing
$A_j$ for column $j$ of $A$,
\[
  \sum_{j\in P} A_j-\sum_{j\in N} A_j=v,\qquad |P|=|N|+1\le6 .
\]
There are $199\,927$ eligible pairs $(P,N)$ to check for each
representative.
Assigning coefficient $-1$ to the last column gives the desired
balanced relation. Its support has size $2|P|\le12$.
\end{proof}

For $d\le2$, apply Lemma~\ref{fourteen} to the first fourteen
agreement columns and omit the second chosen row. On those columns
the two chosen rows coincide, so the same relation works for all
nine rows after we extend it by zeros. For $3\le d\le6$, the last
four lines of the table rule out all completions. We give the integer
encoding details in Appendix~\ref{app:encoding}.

\subsection{Orthogonal frames for \texorpdfstring{$d\ge7$}{d at least seven}}\label{sec:far}
Suppose $d\ge7$. All Hamming distances between rows then lie in
$\{7,8,9\}$.
Group the nine rows according to whether they contain an even or an
odd number of negative entries. At least five rows belong to the
same group. Two such rows differ in an even number of positions,
so their distance must be eight. Their inner product is therefore
$8-8=0$.

We call a set of five mutually orthogonal rows a \emph{frame}.
The enumeration proceeds by classifying frames, extending each
to six rows up to symmetry, and testing the last three rows jointly.

If we make one row positive and transpose the other four, we obtain
a binary orthogonal array $\mathrm{OA}(16,4,2,2)$. In every pair of
its columns, each of the four possible sign pairs occurs four times.
Stufken and Tang \cite[Theorem 2 and Table 3]{stufken} give five
classes when the positive row is distinguished. We may change which
row plays that role. The next calculation shows that three classes
remain. For another use of Fourier methods in counting partial
Hadamard matrices see de Launey and Levin \cite{delauney}.

\subsubsection*{Classification of frames by Walsh inversion}
\begin{lemma}\label{walsh}
Up to signed permutations of rows and columns there are precisely
three orthogonal five-row sign frames of length sixteen.
\end{lemma}
\begin{proof}
Negating a column preserves orthogonality. We therefore treat a
column $v\in\signs^5$ and its negative as a single \emph{type}.
There are $2^5/2=16$ possible types. To reconstruct a frame up to
column signs and order, we need only count how often each type occurs.

Orthogonality constrains the products of pairs of row entries.
We choose labels that preserve these products, so the constraints
become equations for the multiplicities of the types.
We label a type by $u=(\chi_1(v),\ldots,\chi_5(v))$, where
\[
 \chi_i(v)=\prod_{j\ne i}v_j.
\]
Each label is unchanged when $v$ is negated. The labels belong to
$G=\{u\in\signs^5:\prod_i u_i=1\}$, and $u_i u_j=v_i v_j$ determines
whether entries $i$ and $j$ of $v$ agree. This recovers $v$ up to
sign, so the sixteen labels in $G$ correspond exactly to the types.

Let $f(u)$ count columns with label $u$. The sixteen functions
$1$, $u_i$ and $u_i u_j$ for $i<j$ form an orthogonal basis for real
functions on $G$. Indeed, the product of any two distinct functions
on this list changes sign when we flip a suitable pair of coordinates,
so its sum over $G$ vanishes. Expanding $f$ in this basis is called
\emph{Walsh inversion}.

The sum of all counts is 16. Each sum
$\sum_{u\in G} f(u)u_i u_j$ is the inner product of two frame rows
and hence zero. Only the five sums $H_i=\sum_{u\in G} f(u)u_i$
remain to be determined. Since each basis function has squared norm
16, the expansion is
\[
 f(u)=1+\frac1{16}\sum_i H_i u_i .
\]
In fact $8$ divides $H_i$. Let $u^{(i)}$ have its only positive entry
at $i$. Both $\mathbf1$ and $u^{(i)}$ belong to $G$, and
$f(\mathbf1)+f(u^{(i)})=2+H_i/8$ is an integer.

Write $h_i=H_i/8$. If all $h_i$ are nonzero, choose $u_i$ opposite
to the sign of $h_i$ and, if necessary, reverse a coordinate of
smallest magnitude to ensure $u\in G$. Then
$\sum_i h_i u_i\le-\sum_i |h_i|+2\min_i|h_i|\le-3$.
This would give $f(u)\le1-3/2<0$.
Hence a zero coordinate is available and we can make all nonzero
terms negative. Nonnegativity now forces $\sum_i|h_i|\le2$.
At this choice of $u$ we have $f(u)=1-\tfrac12\sum_i|h_i|$,
so the sum is even. Changing row signs multiplies the labels,
and hence the $h_i$, by any element of $G$. We can make all
nonzero $h_i$ positive, using a zero coordinate to adjust the
product of the signs. Up to permutations
we obtain precisely
\[
 (2,0,0,0,0),\quad (1,1,0,0,0),\quad (0,0,0,0,0).
\]
In the first case $f(u)=1+u_1$, so eight types occur twice.
In the second, $f(u)=1+(u_1+u_2)/2$, so four types occur twice
and eight occur once. In the third every type occurs once.
Each case gives a frame, and the distinct numbers of types show
that the frames are inequivalent.
\end{proof}

\paragraph{Orbits of the sixth row.}
Make the first row positive by changing column signs. Columns of
the same type are now identical in the first five rows. We may
permute them freely, so it suffices to record the number of $+1$
entries the sixth row places in each type. For instance, if a type
occurs twice, the two orders $(+1,-1)$ and $(-1,+1)$ give the
same count.

The program \texttt{sixth\_orbits.py} tries all sign rows of length
16 with the last sign fixed to $-1$ to account for negation. It
keeps rows at distance seven through nine from each frame row.
The resulting lists of counts can still be equivalent under
symmetries of the frame.

Of the $5!\,2^5$ ways to permute and negate the five rows, we keep
those preserving the multiplicities of the column types. Each such
symmetry permutes types. When restoring the positive first row flips
a column type occurring $a$ times, its count $c$ becomes $a-c$.
Otherwise the count is unchanged. We retain the lexicographically
least count vector in each orbit. Negating all five rows and restoring
the first row also negates the sixth row.

\paragraph{Completion by three rows.}
Up to symmetry, only 41 choices for the first six rows remain
(Table~\ref{tab:frames}).
In Section~\ref{sec:split} the graph represented possible columns.
Here we have fixed all sixteen columns of six rows, so the vertices
of the graph represent additional \emph{rows}, up to negation. Each row must be at distance seven
through nine from all six fixed rows. Join two vertices when their
rows also meet this distance condition. A choice of three further
rows must be a triangle in this graph.

A triangle guarantees that all pairwise distances are admissible.
It may still leave two vertices with identical distance vectors.
To rule out a triangle, it suffices to find a single
relation shared by all nine rows.

\paragraph{Detection test for a triangle.}
First list the relations among the columns of the six fixed rows.
Each is the difference of the indicators of two disjoint nonempty
sets $P,N$ of equal size. For each fixed row, $P$ and $N$ must
contain equally many positions with sign $+1$. These conditions
are also sufficient. Interchanging $P,N$ just negates the relation.

Each relation describes a pair still tied after six measurements.
A new row breaks the tie precisely when its sums on $P$ and $N$
differ. Thus the three new rows must between them break every tie.
Every triangle fails.

Using the same 41 six-row representatives, the \texttt{scalar} mode
independently tests the triangles. It groups all $65\,536$
vertices of $Q_{16}$ by their distances from the six fixed landmarks.
It tests whether the last three landmarks separate every pair
within each group. Again, no triangle resolves the cube.

\subsection{Exact values and consequences for weighing}
\begin{proof}[Proof of Theorem~\ref{thm:main}]
Lemma~\ref{fourteen} rules out eight landmarks in $Q_{14}$.
In $Q_{16}$, Section~\ref{sec:bases} excludes nine landmarks
for $d\le6$. For $d\ge7$, Lemma~\ref{walsh} and the frame search
exhaust the remaining cases. Repeating rows and deleting columns
propagate these exclusions to all smaller row counts and larger
widths. Lemma~\ref{augment} applied to the two matrices of
Section~\ref{sec:weighing} supplies the matching $9\times15$ and
$10\times18$ detectors. Deleting columns finishes the proof.
\end{proof}

\begin{corollary}\label{coin}
We have $D(8)=14$ and $M(15)=M(16)=M(17)=9$.
\end{corollary}
\begin{proof}
An $8\times15$ binary detector would give a $9\times16$
sign detector by Lemma~\ref{augment}, contradicting
Theorem~\ref{thm:main}. Thus $D(8)\le14$ and $M(n)\ge9$ for $n\ge15$. The first matrix
in Section~\ref{sec:weighing} handles fourteen coins in eight weighings.
The second handles seventeen in nine weighings and restricts to
fifteen or sixteen coins.
\end{proof}

Appendix~\ref{app:certificates} records two consequences for doubly
resolving sets and folded cubes.

\subsection{Lower bounds on the number of unresolved pairs}\label{sec:collisions}
Theorem~\ref{thm:main} shows that nine landmarks always leave at
least one pair unresolved in $Q_{16}$. How close can they come to
resolving the cube? We first find the exact minimum number of
collisions when the landmarks are far apart. We then remove the
distance restriction and use the short relations from both searches
to obtain a bound valid for every choice of landmarks.

\subsubsection{The minimum under a distance constraint}
\begin{theorem}\label{pairs}
Among $9\times16$ sign matrices with minimum projective distance at
least seven, the minimum of $C(W)$ is $544$. Every matrix in this class has
a relation on at most ten columns, and for some matrix the shortest
relation uses exactly ten.
\end{theorem}
\begin{proof}
We repeat the triangle search in Section~\ref{sec:far} using the
\texttt{cost} mode of \texttt{frames.rs}. For each triangle we
examine the shared relations in order of increasing support size $s$,
adding $2^{16-s}$ for each one. We can stop once the sum exceeds
the smallest pair count found so far. By then we have already found
the shortest relation for that triangle. Across all triangles the
smallest sum is $544$, and the largest size of a shortest relation
is ten.

The following nine rows attain $544$. Each integer encodes a row
in binary, with a one for a positive sign and the least significant
bit representing column one.
\[
 (65535,15555,17115,19755,45611,55104,26509,24087,1646).
\]
The 36 pairwise distances lie between seven and nine. Computing the
distance lists of all $65\,536$ vertices verifies the count directly.
\end{proof}
The restriction on the landmark distances matters. The matrix in
\texttt{certificates/near368.txt} has only $368$ collisions. Grouping
vertices with identical distance lists gives $356$ groups of two and
four groups of three. The other vertices are distinguished, so the
count is $356+4\binom32=368$.

\subsubsection{Unrestricted lower bounds}
\begin{theorem}\label{short}
For any set $S$ of nine landmarks in $Q_{16}$ there exist
distinct vertices $x,y$ with $d(x,y)\le12$ and $r_S(x)=r_S(y)$. In particular $C(W)\ge16$.
\end{theorem}
\begin{proof}
Let $d$ be the minimum projective distance between landmarks.
We seek a relation supported on at most twelve columns.
\begin{itemize}
\item If $d\le2$, Lemma~\ref{fourteen} supplies such a relation in
the agreement block.
\item If $3\le d\le6$, the agreement block $A$ has at most thirteen
columns. A balanced relation in $A$ uses an even number of columns,
so it uses at most twelve. If there is no such relation, $A$ is
equivalent to one of the blocks tested in Section~\ref{sec:bases}.
The actual disagreement block satisfies the row-distance conditions.
It must therefore have failed one of the comparisons using at most
twelve columns in total.
\item If $d\ge7$, Theorem~\ref{pairs} gives a relation on at most ten
columns.
\end{itemize}
In each case the relation gives at least $2^{16-12}=16$ collisions.
\end{proof}
We do not know the unrestricted minimum of $C(W)$ for nine landmarks
in dimension sixteen.

For nine landmarks in $Q_{18}$, deleting any two coordinates leaves sixteen with a
relation on at most twelve positions. Thus every deleted pair lies
outside some support, and a single support can account for many
deleted pairs. We quantify the overlap by a covering number.
Let $K(n,b,t)$ be the least number of $b$-subsets of an $n$-set
needed to contain every $t$-subset, with $K(n,b,0)=1$.

\begin{lemma}\label{lem:transfer}
Let $k$ be even, $0\le t\le3$, $r\ge k+t$, and $n=r+t$.
Suppose that every restriction of a sign matrix $W$ to $r$ columns
has a nonzero ternary relation on at most $k$ columns. Then at least
\[
 2^{n-k}K(n,n-k,t)
\]
unordered pairs at Hamming distance at most $k$ are unresolved by $W$.
\end{lemma}
\begin{proof}
Every set of $t$ deleted coordinates avoids the support of some
relation of size at most $k$. Count these relations up to sign.
A support $S$ of size $j$ has cost $2^{k-j}$, the number of units
of $2^{n-k}$ pairs contributed by that relation. Distinct relations
up to sign contribute disjoint pairs.

We replace the supports by $k$-sets without increasing total cost
or losing any deletion set they avoid. Every support has even size,
since a vanishing sum of signs has even length. If $j<k$, then
$n-j\ge r+t-k+2\ge2(t+1)$. Choose $t+1$ disjoint pairs of
coordinates outside $S$ and replace $S$ by its $t+1$ separate
unions with these pairs. Any $t$ deletions outside $S$ miss at least
one of the pairs. Each enlargement costs one quarter as much as $S$,
and there are at most four of them.

Repeat until every set has size $k$ and cost one. These sets need
not themselves support relations. Their complements cover all
$t$-sets, so the original cost was at least $K(n,n-k,t)$.
\end{proof}

\begin{corollary}\label{cover}
For every set of the indicated number of landmarks in $Q_n$, at least
the following numbers of unordered pairs at distance at most twelve
remain unresolved.
\[
\begin{array}{c|rrr|rrr}
 \text{landmarks}&8&8&8&9&9&9\\
 n&14&15&16&16&17&18\\ \hline
 \text{pairs, at least}&4&40&320&16&128&768
\end{array}
\]
\end{corollary}
\begin{proof}
Apply Lemma~\ref{lem:transfer} with $k=12$ and either $r=14$
(Lemma~\ref{fourteen}) or $r=16$ (Theorem~\ref{short}).
If a restriction repeats rows, add distinct landmarks to restore
the count. Any relation for the enlarged set still applies.
For $t>0$ the Sch\"onheim bound \cite[Theorem I]{schonheim} gives
\[
 K(n,b,t)\ge\left\lceil\frac nb K(n-1,b-1,t-1)\right\rceil .
\]
Indeed, the blocks through each point cover all $(t-1)$-sets on
the other points, and each block is counted $b$ times. Starting
at one, the successive lower bounds are $1,5,20$ for eight rows
and $1,4,12$ for nine rows. Multiplication by $2^{n-12}$
gives the table.
\end{proof}

Deleting one landmark from a minimum resolving set of $Q_{18}$ leaves
at least $768$ pairs at distance at most twelve unresolved. Only
the deleted landmark distinguished them, so different deletions give
disjoint collections. Thus at least $10\cdot768=7\,680$ pairs depend
on a single landmark.

\paragraph{Indistinguishable coin configurations.}
For a binary weighing matrix $B$, let $N_j$ count unordered pairs of
distinct configurations $x,y$ with $Bx=By$ and $\bigl||x|-|y|\bigr|=j$.
For the sign matrix $W$ of Lemma~\ref{augment}, we have
$C(W)=2N_0+N_1$ even when $B$ is not detecting. Indeed, equality
of the outputs also requires $t+|x|=u+|y|$. The extra bits $t,u$
can agree in two ways for $j=0$, are forced for $j=1$, and cannot
compensate for $j\ge2$. If $x=y$, then $t=u$.

Thus $N_0+N_1\ge C(W)/2$. For eight weighings of $15$, $16$ or
$17$ coins, Corollary~\ref{cover} gives at least $8$, $64$ or $384$
indistinguishable pairs, respectively, whose heavy-coin counts differ
by at most one. These configurations differ in at most twelve positions
since deleting the extra bit cannot increase distance. For eleven fixed
weighings of $28$ coins, Corollary~\ref{morepairs} below gives at least
$1\,203\,255$ such pairs without the distance restriction.

\section{Entropy and Fourier bounds}\label{sec:fourier}
Section~\ref{sec:count} counted pairs by the support of their
difference. We now count the same pairs by averaging over the input.
For independent uniform $X,Y\in\bits^n$, each of the $2^n$ equal
pairs contributes once, and each unresolved unordered pair contributes
twice. Hence
\begin{equation}\label{count-probability}
 \Pr(WX=WY)=2^{-n}+2\,4^{-n}C(W).
\end{equation}
The term $2^{-n}$ is the probability that $X=Y$. To rule out
$q$ landmarks, it suffices to show that the probability on the left
exceeds this threshold for every $q$-row sign matrix $W$. We first
compare this approach with parity conditioning. Section~\ref{sec:sequential}
then derives a stronger bound by changing the input distribution.

\subsection{Comparison with the entropy bound}\label{sec:parity}
The classical entropy argument for binary weighing matrices bounds
the joint entropy of the responses by the sum of their individual
entropies (Pippenger \cite{pippenger1977}, as presented by
Miller \cite[slide 14]{miller}).
Pad et al.\ \cite[Theorem 6 and Appendix A]{padCdma} use entropy
to bound the number of sign columns. Miller \cite[slide 15]{miller}
conditions on the weight of the input. For comparison we condition
only on its parity. For uniform binary $X$, every entry
of $WX$ has the entropy $H_n$ of $\operatorname{Bin}(n,1/2)$, in nats.
All entries reveal the same fair parity bit. Conditioning on it and
applying subadditivity gives, for a detector,
\begin{equation}\label{entropy}
 n\ln 2\le \ln 2+q(H_n-\ln 2)
 \le \ln 2+\tfrac q2\ln\bigl(\pi e(n+1/3)/8\bigr).
\end{equation}
For the last inequality, add an independent uniform variable on
$[-1/2,1/2]$ to the binomial and use Gaussian maximal entropy at fixed
variance. Stirling's formula gives $H_n=\tfrac12\ln(\pi e n/2)+o(1)$.

\begin{theorem}\label{binary}
For a detecting sign matrix with binary inputs and $r=q/n\to0$,
\begin{equation}\label{estimate}
 n\ln 2\le \ln 2+\tfrac q2\ln(\pi n/4)+q(r/8+r^2/48+O(r^3)).
\end{equation}
In particular,
$\displaystyle\beta(Q_n)\ge 2n/(\log_2 n+\log_2(\pi/4)+o(1))$.
\end{theorem}
For the same $q$ and $n$, the right side of \eqref{estimate} is
smaller than the last expression in \eqref{entropy} by
$\tfrac q2\ln(e/2)+o(q)$. Thus fewer row counts can satisfy the
necessary condition, even though the leading asymptotic term is unchanged.
Our proof uses a test distribution in frequency space. It also yields
finite inequalities that can be optimized uniformly over the unknown matrix.

\subsection{A variational collision inequality}

Two inputs give the same measurements precisely when every entry
of $W(X-Y)$ vanishes. Fourier averaging tests these equalities
simultaneously. For a nonzero difference the complex exponential makes one or more
complete turns around the unit circle and averages to zero. A zero difference
contributes the constant one.

For an integer $k$, the average of $e^{2ikt}$ over $0\le t<\pi$
equals one if $k=0$ and zero otherwise. Applying this identity to
each entry of $W(X-Y)$ gives an integral with one factor per column.

In this section $d$ denotes the alphabet size. Let the input alphabet
be $\{0,\ldots,d-1\}$, $d\ge2$, and take
independent uniform inputs $X,Y$ of length $n$. A sign matrix
$W\in\signs^{q\times n}$ detects this alphabet if $x\mapsto Wx$ is
injective on $\{0,\ldots,d-1\}^n$. Only $d=2$ is needed for the
hypercube. Write $w_j$ for column $j$ of $W$ and use the torus $\T^q=(\R/\pi\Z)^q$. With removable
singularities filled in, set
\[
 K_d(z)=\left(\frac{\sin(dz)}{d\sin z}\right)^2,\qquad
 F(t)=\prod_{j=1}^n K_d(w_j\cdot t).
\]
For each $j$,
$\E e^{2iz(X_j-Y_j)}=|d^{-1}\sum_{a=0}^{d-1}e^{2iaz}|^2=K_d(z)$.
By independence the average of $\exp(2i\,t\cdot W(X-Y))$ is $F(t)$.
Integration annihilates every nonzero frequency, so
\begin{equation}\label{collision}
 P_W:=\Prob(WX=WY)=\pi^{-q}\int_{\T^q} F(t)\,dt\ge d^{-n},
\end{equation}
with equality exactly for detection. In the binary case $K_2(z)=\cos^2 z$.

In fact the integral also recovers the counts by distance used
in Section~\ref{sec:collisions}. Write $C_s(W)$ for the number of
unresolved unordered binary pairs at distance $s$. Then
\[
 \pi^{-q}\int_{\T^q}\prod_{j=1}^n
   \bigl(1+u\cos(2w_j\cdot t)\bigr)\,dt
 =1+2^{1-n}\sum_{s=1}^n C_s(W)u^s .
\]
To see this, expand each cosine into two exponentials. Integration
retains exactly the terms indexed by ternary relations $Wz=0$.
A relation of support size $s>0$ and its negative together contribute
$2^{1-s}u^s$, and they account for $2^{n-s}$ unordered pairs.
At $u=1$ the left side is $2^nP_W$ by the double-angle identity,
giving \eqref{count-probability}. The enumeration and covering
argument bound $\sum_{s=1}^{12}C_s(W)$ in Corollary~\ref{cover}.
The Fourier estimates below bound the value at $u=1$ directly.

Fourier methods have several uses in this area. Bshouty
\cite[Section 2]{bshouty} uses Fourier coefficients to construct and
decode search matrices. For scalar distinct subset sums, Dubroff,
Fox and Xu \cite{dubroff} use probabilistic and isoperimetric arguments,
and Steinerberger \cite[Theorem 1]{steinerbergerSubsetSums} uses a
squared-cosine integral. For bounded nonnegative integer vectors see
Costa, Dalai and Della Fiore \cite[Theorem 2.5]{costa} and the Gaussian
kernel bound of Gu \cite[Theorem 1.2]{guDistinctSums}. Here the number
of rows may grow with $n$. Integration gives the exact lattice collision
probability.

A distribution concentrated where $F$ is large raises the expected
logarithm of $F$ but may have low entropy. The next lemma balances
these terms. Sign symmetry gives the same bound for all matrices.

\begin{lemma}\label{variational}
Let $W\in\signs^{q\times n}$ and let $T$ have a density on the torus, differential entropy $h(T)$, and
a law invariant under coordinate sign changes. Suppose the translates
of its support by $(\pi/2)b$ for even-weight $b\in\{0,1\}^q$ are disjoint
up to null sets. Then
\begin{equation}\label{var}
 \ln P_W\ge (q-1)\ln2-q\ln\pi+h(T)
       +n\E\ln K_d(T_1+\cdots+T_q).
\end{equation}
\end{lemma}
\begin{proof}
Mix the translates uniformly to obtain density $p$. The entropy increases
by $(q-1)\ln2$. Each translate preserves $F$ because $w_j\cdot b$
is even. Restrict the integral to $p>0$ and apply Jensen's inequality
to obtain
$\ln\int F\ge\ln\E_p(F/p)\ge\E_p\ln F+h(T)+(q-1)\ln2$.
Sign invariance makes every column's contribution to
$\E_p\ln F$ the same. The inequality is trivial for log expectation
$-\infty$.
\end{proof}

\subsection{A uniform expansion for larger alphabets}
Near zero, $\ln K_d(z)$ has leading term $-(d^2-1)z^2/3$.
This suggests a Gaussian test distribution. We carry out the expansion
for all $d$ and then specialize to $d=2$ to prove Theorem~\ref{binary}.
\begin{theorem}\label{general}
Suppose the sign matrix $W\in\signs^{q\times n}$ detects the $d$-symbol alphabet. Put
\[
 a=(d^2-1)/3,\qquad B=\frac{d^4-1}{120a^2},\qquad
 C=\frac{d^6-1}{756a^3}.
\]
As $r=q/n\to0$, uniformly for integers $d\ge2$,
\begin{equation}\label{generalbound}
 n\ln d\le \ln2+\tfrac q2\ln(\pi a n/4)
            +q\bigl(Br+(C-4B^2)r^2+O(r^3)\bigr).
\end{equation}
\end{theorem}
\begin{proof}
Take independent $G_i\sim N(0,v/(2an))$ with $1/2\le v\le1$ and let
$T$ be $G$ conditioned on the box $A=\{\max_i|G_i|<\pi/4\}$.
Its translates satisfy Lemma~\ref{variational}. The one-dimensional
Gaussian tail beyond the cutoff in standard deviations $L$ is
$O(e^{-L^2/2}/L)$ and its second moment there is $O(Le^{-L^2/2})$
by integration by parts. Since $L\ge c\sqrt n$, the truncated normal
entropy formula (integrate the log density on the box) gives, for some
absolute $c'>0$,
\[
 h(T)=\tfrac q2\ln(\pi e v/(an))+O(qe^{-c'n}),\qquad
 \Prob(A)=1-O(qe^{-c'n}).
\]
The term involving the logarithm of the normal scale is identical before
and after conditioning. Thus the error is uniform even for large $d$.

Set $g_d(z)=\ln K_d(z/\sqrt a)$ and
$Z=\sqrt a\sum_i G_i\sim N(0,vr/2)$. Since $g_d\le0$,
the conditional log expectation is at least $\E g_d(Z)/\Prob(A)$.
On $|z|\le1/2$, expansion of $\ln(\sin x/x)$ gives
\[
 g_d(z)=-z^2-\frac{d^4-1}{90a^2}z^4
             -\frac{2(d^6-1)}{2835a^3}z^6+O(z^8).
\]
The remainder is uniform because $\sqrt3<d/\sqrt a\le2$.
For completeness the log singularities outside this interval contribute
$O(e^{-c''/r})$ for an absolute $c''>0$. Indeed, with $s=d/\sqrt a$,
\[
 0\le -g_d(z)\le 2\ln(1+2|z|)-2\ln|\sin(sz)|.
\]
The integral of the second term over any unit interval is uniformly
bounded by periodicity and integrability. Sum over successive unit
intervals starting at $1/2$ and their reflections, using the supremum of
the Gaussian density on each. Polynomial tails admit the same estimate.
The Gaussian moments now give
\[
 \E g_d(Z)=-vr/2-Bv^2r^2-Cv^3r^3+O(r^4).
\]
Inserting this in \eqref{var}, using $P_W=d^{-n}$ and absorbing the
exponentially small errors, yields
\[
 n\ln d\le\ln2+\tfrac q2\ln(\pi an/4)
    +q\left(\frac{v-1-\ln v}{2}+Bv^2r+Cv^3r^2+O(r^3)\right).
\]
The choice $v=1-4Br$ minimizes the quadratic coefficient among
$v=1+O(r)$ and proves \eqref{generalbound}.
\end{proof}

\begin{proof}[Proof of Theorem~\ref{binary}]
For $d=2$, $(a,B,C)=(1,1/8,1/12)$.
For the asymptotic lower bound on $\beta$, one need only consider
$q\le 3n/\log_2 n$, where $r=o(1)$ and $q\to\infty$ by
$2^n\le(n+1)^q$. Divide \eqref{estimate} by $q/2$ and convert to bits.
\end{proof}

\subsection{Sampling with limited information about the landmarks}\label{sec:limit}
Return to binary inputs and write $F_W$ for the integrand in
\eqref{collision}. Let $\mu$ be uniform probability on $\T^q$.
For a density $p$ relative to $\mu$, Jensen's inequality gives
\[
 \ln P_W\ge J_\mu(p,W):=\int p\ln F_W\,d\mu-\int p\ln p\,d\mu .
\]
Zero-density terms contribute zero. If either cost diverges the
bound is $-\infty$. We ask how large a lower bound one density can
guarantee simultaneously for all $q\times n$ sign matrices.
Gu~\cite[Theorem 3.3]{guDistinctSums} optimizes a quadratic-form
bound for distinct subset sums in fixed dimension. Here $q$ grows
with $n$ and we allow all probability densities.

\begin{theorem}\label{thm:common}
Put $r=q/n$. As $q\sim 2n\ln 2/\ln n$,
\[
 \frac1q\sup_p\min_W J_\mu(p,W)
 =-\frac12\ln(\pi n/4)-\frac r8-\frac{r^2}{48}
   -\frac{r^3}{64}+O(r^4).
\]
\end{theorem}
Here and below the minimum ranges over all sign matrices, including
those that fail to detect. The first two correction terms agree with the Gaussian estimate
in Theorem~\ref{binary}. To see the significance of the leading
term, fix $\delta>0$ and take
$q=\lfloor 2n\ln 2/(\ln(\pi n/4)-\delta)\rfloor$.
The best guaranteed bound on $\ln P_W$ is then
$-n\ln 2-q\delta/2+o(q)$, below the threshold $-n\ln 2$.
No choice of one common law can exclude this many landmarks.

\paragraph{Why the optimization is tractable.}
Complementing a landmark reverses a row sign. If we complement each
landmark independently with probability one half, every column becomes
a uniform sign vector. Thus the average of $\ln F_W(t)$ is the same
for every starting matrix. The density proportional to the exponential
of this average attains the resulting upper bound for every matrix.
The main analytic step is to show that the small regions where all
cosines have magnitude close to one account for the optimum.

\begin{theorem}\label{thm:gram}
Suppose $q\sim 2n\ln 2/\ln n$ and $k\ge1$ satisfies $k^2\ln n=o(q)$.
For each $G=WW^\top$ choose a density $p_G$ relative to $\mu$.
Then for all sufficiently large $n$ there exists a sign matrix $W$
with no nonzero ternary vector of support at most $k$ in its kernel,
such that
\[
 J_\mu(p_{WW^\top},W)\le -\tfrac q2\ln(\pi n/4)+o(q).
\]
The error is uniform over these choices of densities.
\end{theorem}
The entry $G_{ij}$ is $n$ minus twice the distance between landmarks
$i$ and $j$. For orthogonal rows, complementing any subset of landmarks
leaves $G=nI_q$ unchanged. The same averaging argument then applies.
For general $n$ we concatenate orthogonal blocks and keep the remaining
columns fixed. The examples contain explicit longer relations, so a
procedure that recognizes and discards these blocks can escape this
argument. Appendix~\ref{app:limit} proves both theorems and extends
the upper estimates to discrete integration rules.

\subsection{Choosing the input law column by column}\label{sec:sequential}
The preceding estimates change the measure in a Fourier integral.
We now change the distribution of the hidden string itself. Use
sign inputs $X\in\signs^n$ in place of binary inputs, an affine
change that preserves injectivity. If $W$ detects, then
$H(WX)=H(X)$ for every input law. We construct one for which this
equality imposes a stronger restriction on the number of rows.

\begin{theorem}\label{sequential}
Let $1\le q\le n$ and $W\in\{-1,1\}^{q\times n}$. If $x\mapsto Wx$
is injective on $\{-1,1\}^n$, then uniformly as $q/n\to0$,
\[
 n\ln2\le\ln2+\frac q2\ln\frac{\pi n}{8}
                   +O\big(q\sqrt{q/n}\big).
\]
Consequently the metric dimension satisfies
\[
 \beta(Q_n)\ge \frac{2n}{\log_2 n+\log_2(\pi/8)+O(1/\sqrt{\log n})}.
\]
\end{theorem}

\begin{proof}
\textit{A bound for the output.}
Let $X$ have any law on the sign cube. Put $A=WW^\top$. For any
positive definite $S$ write $\norm{y}^2=y^\top S^{-1}y$.
Changing one sign changes the output by twice a sign column,
congruent modulo four to $2\mathbf1$. Thus $WX$ lies in the union
of two translates of $4\mathbb Z^q$. Let $C$ identify its translate
and add independent noise $U$ uniform on $[-2,2]^q$. Conditional on
$C$, the translated noise cubes have disjoint interiors. Hence
\[
 H(WX)=H(C)+h(WX+U\mid C)-q\ln4 .
\]
Comparing each conditional density with the density of $N(0,S)$
by nonnegativity of relative entropy and using $\E UU^\top=4I/3$ gives
\begin{equation}\label{out}
 H(WX)\le \ln2+\tfrac q2\ln(\pi/8)+\tfrac12\ln\det S+
 \tfrac12\E\norm{WX}^2+\tfrac23\tr S^{-1}.
\end{equation}
Here $H$ and $h$ denote discrete and differential entropy respectively.
No independence of the coordinates of $X$ is assumed.

\textit{Choosing the input.}
If the remaining columns can easily correct an imbalance in some
direction, there is little reason to spend entropy correcting it now.
The inverse matrix $M_j$ therefore gives such directions less weight.

At the step when we choose sign $j$, the remaining columns are
$w_{j+1},\ldots,w_n$. Set $t=\sqrt{q/n}$ and $S=t(nI+A)$. Define
\[
 M_j=\left(S+\sum_{k>j}w_kw_k^\top\right)^{-1}\quad(0\le j\le n),
 \qquad h_j=w_j^\top M_j w_j\quad(1\le j\le n).
\]
In particular $M_n=S^{-1}$, $M_0=(S+A)^{-1}$, and
$0<h_j\le q/(tn)=t$ because a column has squared length $q$.
The rank-one inverse and determinant identities give
\begin{align}
 M_jw_jw_j^\top M_j&=(1+h_j)(M_j-M_{j-1}),\label{tel}\\
 \sum_j\ln(1+h_j)&=\ln\det(S+A)-\ln\det S.\label{det}
\end{align}
Cauchy--Schwarz gives $h_j^2\le q\|M_jw_j\|_2^2$. Taking traces in
\eqref{tel} and summing therefore yields
\begin{equation}\label{sq}
 \sum_j h_j^2\le q(1+t)\tr S^{-1}\le q(1+t)t .
\end{equation}
The last inequality uses $\tr S^{-1}\le q/(tn)=t$.
This estimate controls the accumulated error from replacing each
$\ln(1+h_j)$ by $h_j$.

For $i=1,\ldots,n$ choose the conditional law given $X_1,\ldots,X_{i-1}$ by
\[
 u_i=-\sum_{j<i}w_i^\top M_jw_j\,\xi_j,\quad
 m_i=\max(-1,\min(1,u_i)),
\]
\[
 \Pr(X_i=1\mid X_1,\ldots,X_{i-1})=(1+m_i)/2,\quad
 \xi_i=X_i-m_i .
\]
Here $u_i$ is the desired bias, $m_i$ is the closest admissible bias,
and $\xi_i$ is the part of the sign that was unpredictable given
the earlier signs. These differences, called innovations, have zero conditional mean, conditional
variance $1-m_i^2\le1$, and conditional range of length at most two.
In particular different innovations are uncorrelated. The coefficients
$w_i^\top M_jw_j$ depend only on the fixed matrix $W$. Hoeffding's
lemma applied conditionally, one sign at a time, gives
$\E e^{a u_i}\le e^{a^2 v_i/2}$ for every real $a$, where
\[
 v_i=\sum_{j<i}(w_i^\top M_j w_j)^2
 \le(1+t)w_i^\top(M_{i-1}-M_0)w_i
 \le(1+t)h_i .
\]
This uses \eqref{tel} and $M_{i-1}\preceq M_i$.
For completeness, the conditional log moment generating function
of $\xi_i$ has value and derivative zero at zero. Its second derivative
is the variance under exponential tilting, at most one since the support
has diameter two. Integrating twice gives the stated conditional bound.

\textit{Cost of choosing the signs.}
For $|m|\le1$ the entropy deficit of a sign of mean $m$ satisfies
\[
 d(m)=\tfrac12[(1+m)\ln(1+m)+(1-m)\ln(1-m)]
 =\sum_{k\ge1}\frac{m^{2k}}{2k(2k-1)}
 \le \tfrac12m^2+(\ln2-\tfrac12)m^4 .
\]
The series extends to the endpoints by continuity. Integrating
$\Pr(|u_i|>x)\le2e^{-x^2/(2v_i)}$ gives $\E u_i^4\le16v_i^2$
(with the zero case immediate). Thus by the entropy chain rule and
\eqref{sq},
\begin{equation}\label{cost}
 n\ln2-H(X)=\sum_i\E d(m_i)
 \le\tfrac12\sum_i\E u_i^2+O(qt).
\end{equation}

\textit{Cost of the residual sum.}
If the desired biases were all admissible, the input would be
$Y=\xi+u$. In general write $X=Y+e$ with $e=m-u$. The
coefficient of $\xi_j$ in $WY$ is
\[
 w_j-\sum_{i>j}w_iw_i^\top M_jw_j=SM_jw_j.
\]
By orthogonality of the innovations,
\begin{align}
 \sum_i\E u_i^2+\E\norm{WY}^2
 &=\sum_j\E\xi_j^2\, w_j^\top M_j
 \left(\sum_{i>j} w_iw_i^\top+S\right)M_j w_j
 =\sum_j\E\xi_j^2 h_j\le\sum_j h_j .\label{ideal}
\end{align}
Also $\E\norm{WY}^2\le\sum_j w_j^\top M_jSM_jw_j
\le(1+t)\tr(S(M_n-M_0))\le(1+t)q$ by \eqref{tel}.

For the error caused by clipping, set $v=t(1+t)$. Integration of
the same tail bound gives
\[
 \E e_i^2=\E(|u_i|-1)_+^2
 \le\int_1^\infty 4x e^{-x^2/(2v)}\,dx=4v e^{-1/(2v)} .
\]
Since $S\succeq tWW^\top$, the squared operator norm of
$S^{-1/2}W$ is at most $1/t$. Consequently
\[
 D:=\E\norm{We}^2\le4nv e^{-1/(2v)}/t=o(qt^2)
\]
using $n=q/t^2$. Cauchy--Schwarz bounds the increase in terminal
energy by $2\sqrt{(1+t)qD}+D=o(qt)$. This controls the cross term
without assuming independence of the clipping errors.

\textit{Combining the costs.}
By \eqref{cost} and \eqref{ideal},
\[
 n\ln2-H(X)+\tfrac12\E\norm{WX}^2
 \le\tfrac12\sum_j h_j+O(qt)
 \le\tfrac12\ln\frac{\det(S+A)}{\det S}+O(qt),
\]
where $h-\ln(1+h)\le h^2/2$ for $h\ge0$ and we used
\eqref{sq} and \eqref{det}. For a detector $H(X)=H(WX)$.
Adding \eqref{out} cancels both the energy and $\ln\det S$.
The arithmetic--geometric mean inequality on the eigenvalues gives
\[
 (\det(S+A))^{1/q}\le\tr(S+A)/q=n(1+2t).
\]
This proves the first assertion. For the second, it suffices to
consider $q\le3n/\log_2 n$. The counting inequality
$2^n\le(n+1)^q$ then gives $1/q=o(t)$. Divide by $q/2$ and
convert to bits. \end{proof}

\paragraph{A finite test.}
For specific dimensions, a single bound on the size of every correction
loses too much. We retain the contribution of the initial inverse $M_0$
and use a larger smoothing variance only in directions where
$WW^\top$ has a large eigenvalue. The resulting test involves just
one real variable, an eigenvalue of $WW^\top/n$.
\begin{theorem}\label{spectral}
Let $r=q/n$, $a>0$, $d=r/a\le0.45$, $b=0.3$, and set
\[
 c=0.81,\quad k=(1-d)/2,\quad C=r(1/4+d/12),\quad
 f(v)=\max(0,c(v_+)^2-kd v_+),\quad v_+=\max(v,0).
\]
For $\lambda\in[0,q]$, define
\[
 s=\max(a,b\lambda),\quad T=s+\lambda,\quad
 L(\lambda)=\tfrac12\ln T+C(1/s-1/T)
       +\frac{\lambda}{r}f\left(d-\frac{(1+d)r}{T}\right).
\]
For a detecting sign matrix $W$ with eigenvalues $\lambda_j$ of $WW^\top/n$,
\[
 \frac{(n-1)\ln2}{q}-\tfrac12\ln(\pi n/8)-\frac2{3an}
 \le \frac1q\sum_{j=1}^q L(\lambda_j).
\]
In particular, if an affine function majorizes $L$ on $[0,q]$ and
its value at one is strictly less than the left side, then
$\beta(Q_n)\ge q+1$.
\end{theorem}

The average eigenvalue is one, so the entire spectrum can be handled
by a single straight line. The proof and the check of these lines are in
Appendix~\ref{app:sequential}. For example, at $n=1025$, $q=214$
we take $a=0.64$ and slope $0.407$. The strict inequality excludes
214 rows, giving $\beta(Q_{1025})\ge215$. Some comparisons are
\[
\begin{array}{l|rrrrrr}
n&72&100&500&909&1024&1025\\\hline
\text{Fourier lower bound (Section~\ref{sec:finite})}&24&31&115&191&211&211\\
\text{With sequential entropy}&25&32&117&194&214&215
\end{array}
\]
Every dimension from 244 through 1025 gains at least one landmark.
For smaller dimensions, we retain the Fourier bound whenever the new test gives no gain.

\section{Finite Fourier bounds}\label{sec:finite}
We return to binary inputs. Even a perfect set of landmarks gives
the same distance vector twice when we draw the same vertex twice.
This happens with probability $2^{-n}$. Any excess over this value
comes from distinct vertices that the landmarks fail to distinguish.
Our task is to prove such an excess for \emph{every} choice of $q$
landmarks, however small the excess may be.

We measure it on a logarithmic scale. By \eqref{count-probability},
\[
 \ln(2^nP_W)=\ln\bigl(1+2^{1-n}C(W)\bigr).
\]
We call a certified lower bound on this quantity the \emph{gap}.
A positive gap rules out $q$ landmarks and proves $\beta(Q_n)\ge q+1$.
The tests below differ in how much they use about the unknown matrix
$W$. Appendix~\ref{app:numeric} gives the calculations in the same order.

\begin{theorem}\label{finite}
The following are lower bounds on the number of landmarks.
\[
\begin{array}{c|rrrrrrrrrr}
 n&20&24&26&29&93&224&481&688&748&881\\\hline
 \beta(Q_n)\ \ge&10&11&12&13&30&60&112&151&162&186
\end{array}
\]
\end{theorem}
The five entries from $224$ onwards follow from rotational symmetry
(Section~\ref{sphere}). For the first five we use a discrete grid
(Section~\ref{sec:grid}). Dimension $29$ illustrates why the choice
of distribution matters. On the grid used there, no single
distribution in the Jensen bound excludes all twelve-row matrices.
Allowing the distribution to depend on the signs of the row inner
products suffices. Sections~\ref{ellipsoid}
and~\ref{harmonic} refine the spherical test and give further bounds:
\[
\begin{array}{c|rrrrrrrrrr}
 n&61&238&369&374&379&570&634&737&792&909\\\hline
 \beta(Q_n)\ \ge&22&63&90&91&92&129&141&160&170&191
\end{array}
\]
The tests apply to all sign matrices, including those with repeated
rows. Repeating a row preserves detection, so excluding $q$ rows also
excludes every smaller row count.
Deleting columns of a detector propagates each lower bound to larger $n$.

In particular, $\beta(Q_{29})\ge13$ implies $M(28)\ge12$ by
Lemma~\ref{augment}. The upper bounds at dimensions 26 and 29
already follow from the product bound and the tables of Lu and Ye
as detailed in Appendix~\ref{app:certificates}.

\subsection{A finite bound from projections of spheres}\label{sphere}
Every sign column has length $\sqrt q$. If the sampling distribution
is rotationally invariant, the projection onto any one column has
the same law as the projection onto any other. The resulting
bound depends only on the dimensions of $W$.

Let $T$ be the first $q$ coordinates of a point
uniform on the radius-$R$ sphere in $\R^D$, where $0<R\le1$ and
$D>q+2$. The shortest nonzero even shift on the torus has length
$\pi/\sqrt2>2R$, so the supports in Lemma~\ref{variational} are disjoint.

The radius controls a trade-off. Near the origin the cosine factors
are close to one, but a distribution confined to a small ball has
low entropy. Projecting from a higher dimension lets us vary how
strongly the mass concentrates near the origin while keeping the
same outer radius.

Let $U$ be the first coordinate of a uniform point on the unit sphere
in $\R^D$. For every column $w_j$, the projection $w_j\cdot T$ has
the law of $R\sqrt q\,U$. Thus Lemma~\ref{variational} gives
\[
 \ln(2^nP_W)\ge (n+q-1)\ln2-q\ln\pi+h(T)
                    +n\E\ln\cos^2(R\sqrt q\,U).
\]
Only a one-dimensional expectation remains. Appendix~\ref{app:sphere}
evaluates the entropy and bounds the error from truncating the
Fourier series of the logarithm.
For a resolving set,
only identical inputs collide, so $2^nP_W=1$ and the logarithm is
zero. At $n=224$ the bound is strictly positive for every choice
of 59 rows. Hence $\beta(Q_{224})\ge60$. Table~\ref{tab:project}
gives the parameters for all five applications.

\subsection{Discrete measures and the role of odd inner products}\label{sec:grid}
A sphere treats all directions alike. In odd dimensions, however,
two sign rows cannot be orthogonal. We will exploit this restriction
by choosing the signs of the sampling coordinates after seeing the
matrix. A finite grid lets us compare this choice with the best
distribution fixed in advance.

First we explain why the grid gives the exact integral. The integrand
contains only finitely many frequencies, so a sufficiently fine grid
averages every nonconstant term to zero. For any integer $p>n$, replace torus
integration in \eqref{collision} by a uniform average at
$t_i=\pi(k_i+\theta_i)/p$, $0\le k_i<p$, with arbitrary fixed offsets.
The result is unchanged. Each coordinate frequency of $W(X-Y)$ has
absolute value at most $n$, and the geometric series kills every nonzero
one. This freedom lets us avoid the zeros of the cosine.

\paragraph{A product test.}
We begin with independent coordinates. Symmetry removes the column
signs, and the sum of independent binomial variables with the same
success probability is again binomial. Thus a single binomial average
will suffice for all columns. We use logarithms to base two throughout
this subsection.

Let $0\le m_i<p/2$ be integers with odd sum $m_*$. Take independent
$U_i\sim\operatorname{Bin}(m_i,1/2)$, and use the law of
$\pi(U_i-m_i/2)/p$ with a uniform even shift as in Lemma~\ref{variational}.
Use even $p$, so the shifts preserve the grid. The translated supports
are disjoint and the offsets can be chosen to accommodate the half-integers.
Writing $H^{(2)}_m$ for binomial entropy in bits, the discrete form of
the same Jensen argument gives
\begin{equation}\label{product}
 \log_2 P_W\ge -q\log_2 p+q-1+\sum_i H^{(2)}_{m_i}
     +n\E\log_2\cos^2\!\left(\frac{\pi(U-m_*/2)}p\right),
\end{equation}
where $U\sim\operatorname{Bin}(m_*,1/2)$. This follows from symmetry
of every centered summand. The odd sum avoids any infinite logarithm.

For $q-r'$ copies of $m$ and $r'$ copies of $m+1$, the following
$(q,n,p,m,r')$ make the right side strictly larger than $-n$:
\[
 (9,20,32,8,1),\quad (10,23,32,7,1),\quad
 (11,26,32,6,1),\quad (29,93,128,29,28).
\]
The second certificate applies at $n=24$ by deletion.
The file \path{anc/finite/witnesses.csv} gives one such test for each
$9\le q\le210$. Appendix~\ref{app:grid}
explains the choice of adjacent sizes and the numerical checks.

\paragraph{The best matrix-independent Jensen test.}
Could dependence among the coordinates improve the product test?
We first allow any joint law on a fixed grid, subject to choosing it
before $W$ is known. Write $F_W$ for the integrand in
\eqref{collision}. The next theorem gives the best bound obtainable
by Jensen's inequality in this order of choice.

\begin{theorem}\label{minimax}
Let $G$ be a finite grid invariant under coordinate sign changes, on
which $\cos(\eta\cdot t)\ne0$ for every $t\in G$ and $\eta\in\signs^q$. For $\eta$ a uniform sign
vector put
\[
 g(t)=\E_\eta\log_2\cos^2(\eta\cdot t),\qquad
 S_G=|G|^{-1}\sum_{t\in G}2^{ng(t)}.
\]
If $P$ ranges over probability laws on $G$ and $W$ over all $q\times n$
sign matrices, then
\[
 \max_P\min_W\left[H^{(2)}(P)-\log_2 |G|
                  +\E_P\log_2 F_W(t)\right]=\log_2 S_G .
\]
\end{theorem}
\begin{proof}
Fix $P$. The minimum is at most the average under independent uniform
flips of the rows of any one matrix. At each $t$ the averaged logarithm
is $ng(t)$. The entropy inequality obtained by applying Jensen to
$2^{ng(t)}/P(t)$ bounds the resulting expression by $\log_2 S_G$.
Conversely the probability law proportional to $2^{ng(t)}$ is invariant
under coordinate sign changes. For this law every matrix gives the
same expected logarithm, and equality holds in Jensen.
\end{proof}

\paragraph{A change of measure on signs.}
We now choose the law after seeing $W$. We keep the magnitudes
of the grid coordinates fixed and adjust the probabilities of their
signs. To see why this can help, suppose the first two rows agree
more often than they disagree. When the first two coordinates have
equal nonzero magnitudes and opposite signs, their contributions
to $w_j\cdot t$ cancel in every column where the rows agree.
Equal signs instead give cancellation where the rows disagree.

For odd $n$ these two counts always differ. To use this imbalance
we must account for the full logarithm of the cosine, including the
other coordinates. We choose one coordinate
and bias its sign relative to each of the others. The gain in the
expected logarithm is linear in the size of the bias, whereas the
entropy cost is at most quadratic (Lemma~\ref{star}).

\paragraph{Exclusion of twelve rows in dimension 29.}
Take $p=32$ and $t_i=\pi u_i/(2p)$, with the first eleven $u_i$
odd and the last even, all modulo $2p$. Every signed sum of the
$u_i$ is odd, so no cosine vanishes. On this same grid we compare
the best common law of Theorem~\ref{minimax} with the sign bias just
described. The exact sums in Appendix~\ref{app:grid} give
\[
  2^{29} S_G < 0.990,\qquad 2^{29} P_W > 1.0036 .
\]
The detection threshold is one on this scale. Thus the best common
law falls short even though a law chosen for each matrix proves a
uniform exclusion. Multiplying the excess over one by $2^{28}$ gives
the number of unresolved pairs by \eqref{count-probability}.
We use the exact integer comparison to retain the full precision.

\begin{corollary}\label{gridpairs}
Any twelve landmarks in $Q_{29}$ fail to resolve at least $979\,184$
unordered pairs of distinct vertices.
\end{corollary}
\begin{proof}
Let $L$ and $D$ be the lower bound and threshold in
Table~\ref{tab:grid-sums} of Appendix~\ref{app:grid}. For $C$
unresolved unordered pairs, $1+C/2^{28}=2^{29}P_W\ge L/D$.
Thus $C\ge\lceil 2^{28}(L-D)/D\rceil=979\,183$. Complementing both
vertices preserves a collision. A fixed unordered pair would consist of
complementary vertices, whose distances to any landmark sum to 29
and hence differ. Therefore $C$ is even.
\end{proof}

\begin{proof}[Conclusion of the proof of Theorem~\ref{finite}]
The four product witnesses, Corollary~\ref{gridpairs},
and the five spherical witnesses each give $P_W>2^{-n}$ at the
specified excluded row count. Equation~\eqref{collision} concludes the proof.
\end{proof}

\subsection{Deforming the sphere}\label{ellipsoid}
The grid test used correlations between one row and the others.
We can use many correlations at once by changing the shape of the
projected sphere. If the columns tend to point in a particular
direction, compressing the distribution along that direction shortens
many projections. The cost is a loss of entropy. We choose the
deformation so that the improvement in the cosine terms outweighs
this loss.

We return to natural logarithms. Put $G=WW^\top$ and let $T$ have the projected
sphere law of Section~\ref{sphere}. For a symmetric matrix $A$ with
$\|A\|_{\rm op}\le\rho<1$, use $ST$ with $S=(I-A)^{1/2}$ and the same
uniform even shifts. Assume $R^2(1+\rho)<9/8$. The support before
shifting fits in a ball of radius less than $\pi/(2\sqrt2)$, so the
shifts are disjoint. The change of variables adds $\frac12\ln\det(I-A)$
to the entropy. Set
\[
 y_j=w_j^\top A w_j/q,\qquad z_j=1-y_j,\qquad
 f(y)=\E\ln\cos^2(R\sqrt{q(1-y)}\,U),
\]
where $U$ is a unit sphere coordinate in dimension $D$. The quantity
$z_j$ is the ratio $\|Sw_j\|^2/\|w_j\|^2$. By rotational
symmetry of $T$, each column contributes $f(y_j)$. Jensen's inequality
on the shifted density therefore gives
\begin{equation}\label{ell}
 \ln(2^n P_W)\ge (q-1+n)\ln2-q\ln\pi+h(T)
  +\tfrac12\ln\det(I-A)+\sum_j f(y_j).
\end{equation}
We do not require sign invariance after deformation.

\paragraph{A guaranteed gain from pair correlations.}
Suppose $f(y)\ge a+By-cy^2$ on $[-\rho,\rho]$ with $B,c>0$.
Write $J_0=(q-1+n)\ln2-q\ln\pi+h(T)+na$. If $n$ is odd take one
block of all rows and $h=1$. If $n\equiv2\pmod4$, group rows by
parity of the number of minus signs and set $h=2$. In either case
$|G_{ij}|\ge h$ on distinct indices within a block. Indeed $G_{ij}$
equals $n$ minus twice the Hamming distance.

Choose the off-diagonal entries of $A$ within each block to have
the signs of the corresponding entries of $G$, all with a common
small magnitude for that block. Set all other entries to zero.
Each row pair then makes a nonnegative contribution to the
linear term.
\[
 B\sum_j y_j=\frac Bq\operatorname{tr}(AG)
            =\frac Bq\sum_{i\ne k}|A_{ik}|\,|G_{ik}|.
\]
Since $A$ has zero diagonal, the entropy loss has no linear term.
Appendix~\ref{app:ellipsoid} bounds the two costs and chooses
the magnitudes. Minimizing over the possible block sizes gives a
lower bound $J$ on $\ln(2^nP_W)$ independent of the matrix.

In dimension 29 the grid already excludes twelve landmarks.
How many pairs must those landmarks leave unresolved? By
\eqref{count-probability}, a larger lower bound on $P_W$ gives
a larger lower bound on the pair count. The deformed sphere gives
a stronger estimate here than the grid.
Table~\ref{tab:deform} gives the values of $J$.
\begin{corollary}\label{morepairs}
Every twelve landmarks in $Q_{29}$ leave at least $2\,406\,510$
unordered pairs unresolved.
\end{corollary}
\begin{proof}
Put $x=8925/10^6$. As in Corollary~\ref{gridpairs}, the count is at least
$2^{28}(e^x-1)\ge2^{28}\sum_{k=1}^6 x^k/k!>2\,406\,509$.
\end{proof}

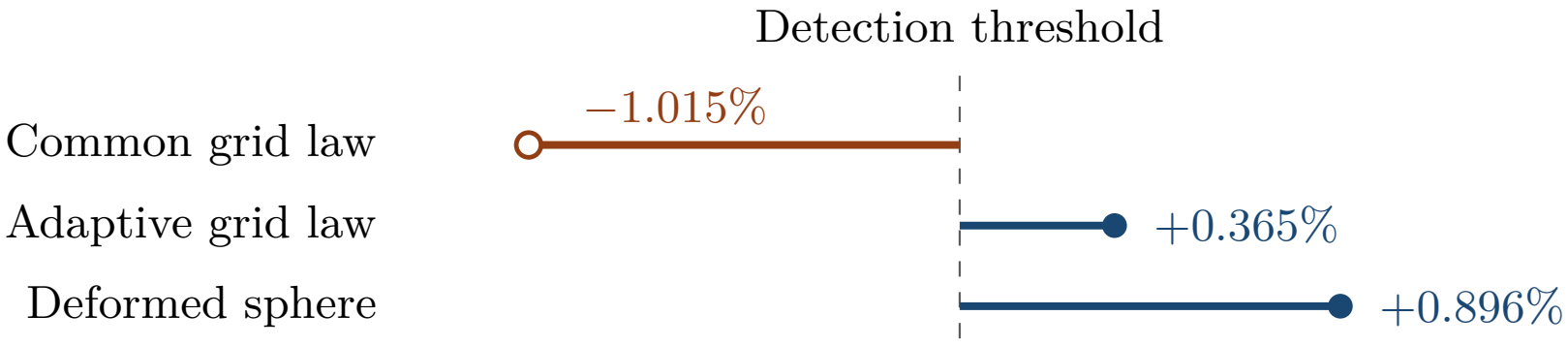
\begin{figure}[ht]
\centering
\begin{tikzpicture}[x=2.9cm,y=.55cm,font=\small]
 \draw[black!65,dashed] (0,-.4) -- (0,3.05);
 \node[above] at (0,3.05) {Detection threshold};
 \foreach \pos/\name in {2/{Common grid law},1/{Adaptive grid law},0/{Deformed sphere}}{
   \node[anchor=east] at (-1.33,\pos) {\name};
 }
 \draw[inkrust,line width=1.5pt] (0,2) -- (-1.01505,2);
 \draw[inkrust,fill=white,line width=.9pt] (-1.01505,2) circle (2.4pt);
 \node[anchor=south,inkrust] at (-.67,2) {$-1.015\%$};
 \foreach \pos/\val/\pct in {1/.36477/0.365,0/.89649/0.896}{
   \draw[inkblue,line width=1.5pt] (0,\pos) -- (\val,\pos);
   \fill[inkblue] (\val,\pos) circle (2.4pt);
   \node[anchor=west,inkblue] at (\val+.05,\pos) {$+\pct\%$};
 }
\end{tikzpicture}
\caption{Twelve landmarks in $Q_{29}$. Each test is compared with
$2^{-29}$, shown as zero relative change. The open circle bounds the best common-law Jensen estimate from
above. The filled circles give certified lower bounds on $P_W$.
Percentages are rounded.}
\label{fig:threshold}
\end{figure}

Figure~\ref{fig:threshold} compares the two grid tests with the
deformed sphere. The latter gives the stronger pair count because
$2^nP_W-1$ is proportional to $C(W)$ by \eqref{count-probability}.

\subsection{A degree-four harmonic correction}\label{harmonic}
If the rows are mutually orthogonal, $WW^\top=nI$. In that case
every unit vector $v$ gives the same sum of squared projections,
\[
 \sum_j(v\cdot w_j)^2=v^\top WW^\top v=n .
\]
The fourth powers can still distinguish directions. A few large
projections contribute more to the sum of fourth powers than many
small ones with the same sum of squares. This motivates a correction
of degree four.

We first check whether the columns after deformation concentrate
along a single direction. If the largest eigenvalue of $SGS$ is at
least $Ln$, we shrink the distribution along a corresponding
eigenvector by a factor $\sqrt{1-\alpha}$. Otherwise the eigenvalue
bound controls the fourth-degree calculation below.

Let $X$ be uniform on the unit sphere in $\R^D$. We change its density
before projection by the factor
\[
 g(X)=\frac{(1+tH(X))^2}{1+t^2},\qquad
 \E H=0,\qquad \E H^2=1 .
\]
Here $H$ is a homogeneous polynomial of degree four with zero
Laplacian, chosen to increase the expected log integrand. Squaring
keeps the density nonnegative, and the two moment conditions give
$\E g=1$. For small $t$, the change in the expected log integrand
has a linear term, while the entropy cost starts at order $t^2$.

Appendix~\ref{app:harmonic} constructs $H$ from the column directions
and bounds both terms. In dimension 792 the correction alone
excludes 169 landmarks, even when all rows are mutually orthogonal.
Thus the fourth powers distinguish directions in a case where the
squares give no information. Table~\ref{tab:degree} gives the six
applications.

\newpage
\subsection{Comparison with parity entropy}\label{sec:comparison}
Consider $Q_{29}$. A single distance has the same distribution as
the number of heads in 29 fair coin tosses. In bits its entropy is
\[
 H_{29}^{(2)}=-\sum_{k=0}^{29}p_k\log_2 p_k\simeq 3.47593,
 \qquad p_k=2^{-29}\binom{29}{k}.
\]
Since $d(x,v)\equiv |x|+|v|\pmod 2$, every distance reveals the
same bit, the parity of $|x|$.
Counting that bit only once, \eqref{entropy} requires
\[
 q\ge\left\lceil\frac{29-1}{H_{29}^{(2)}-1}\right\rceil
   =\lceil 11.30887\ldots\rceil=12.
\]
Thus the entropy test leaves twelve landmarks possible. For those
same twelve landmarks the Fourier test in Table~\ref{tab:deform} gives
\[
  2^{29}P_W\ge \exp(0.008925)>1.
\]
The excess over one comes from distinct vertices with equal distance
vectors. Thus we obtain $\beta(Q_{29})\ge13$, one more than the entropy
bound gives. Whether thirteen suffice remains open.

We make the same comparison across dimensions.
For each $20\le n\le1025$ let $L_n$ be one plus the greatest excluded
row count among the 219 tests of width at most $n$. Put $H_n^{(2)}=H_n/\ln 2$. In 999 of these
1006 dimensions we certify a strict improvement over the integer
bound from the first inequality in \eqref{entropy}. Specifically,
\[
  (L_n-1)(H^{(2)}_n-1)\ge n-1
\]
still holds with the entropy rounded down. Thus parity entropy permits
$L_n-1$ rows. The comparison is with this particular entropy inequality.

\section{Constructions and upper bounds}\label{upper}
For upper bounds we fix the number of landmarks and ask how many
coordinates they can resolve. Ternary matrices enter because half
the difference of two sign rows has entries in $\ternary$.
Conversely, we can encode a ternary row by a pair of sign rows.
This is the step that turns the six-row matrix below into constructions
for dimensions 22 and 27.

Let $E(q)$ and $T(q)$ be the
largest widths of binary-input detectors with $q$ rows and entries
in $\signs$ and $\{-1,0,1\}$, respectively. Mow calls sign matrices \emph{bipolar}
and reserves \emph{binary} for zero-one entries. The next three rules
are his transformations. We include proofs to specify the instances
used by our certificates.

\begin{lemma}[Mow {\cite[Theorems 9, 8 and 5, p.~96]{mow}}]\label{build}
For $a\ge b\ge1$,
\begin{align*}
 T(b)&\ge E(b)+b-1,\\
 E(a+b)&\ge E(a)+T(b),\\
 T(a+b)&\ge T(a)+T(b)+b.
\end{align*}
\end{lemma}
\begin{proof}
In Theorem 9 take $h=0$, $H=I_{b-1}$ and permute rows.
This appends the first $b-1$ unit columns to a
sign detector. In a ternary relation the sign block contributes the
same parity in every row. The last row forces this parity to be even,
so all unit-column coefficients vanish.

For the second inequality use Theorem 8 with $m_2=a$, $m=b$,
an $a$-row sign detector $A$ and a
$b$-row ternary detector $D$. Start with $A$ followed vertically by
a copy of its first $b$ rows. Adjoin a block with one column for each
column of $D$. Prescribe signs in top row $i$ and copy $a+i$ with
half-difference $D_{ij}$, taking two pluses for a zero. Fill unpaired
positions with pluses. Subtraction recovers the $D$ measurements,
then the top rows recover the $A$ measurements.

Finally, in Theorem 5 take $D_1=D$, $D_0=-D$, $H_1=I_b$,
$H_0=0$ and zero padding. With ternary detectors $A,D$ of heights
$a,b$, permuting the rows gives the block
matrix
\[
 \begin{pmatrix}
 A_{1:b}& D & I_b\\
 A_{b+1:a}&0&0\\
 A_{1:b}&-D&0
 \end{pmatrix}.
\]
The paired differences in a ternary relation give $2Dy+z=0$.
Parity forces $z=0$, then $y=0$, and the remaining relation on $A$
is trivial.
\end{proof}

The first two rules yield $E(a+b)\ge E(a)+E(b)+b-1$.
This width already appears in the Khachatrian--Martirossian
construction reproduced in \cite[Theorem 3, p.~95]{mow}, and also
in Theorem 10 there. Equal-block ternary doubling is the
Cantor--Mills construction in \cite[Corollary 2, p.~95]{mow}.
Combining transformations is explicit in \cite[Fig.~1, p.~97]{mow}.

\paragraph{What can the three rules attain without extra seeds?}
Let $B(q)=\sum_{i=0}^{q-1}\operatorname{popcount}(i)$, where
$\operatorname{popcount}$ counts ones in the binary expansion.
Mow \cite[eq.~(3), Table~I and text following Theorem~5]{mow}
gives classical widths $B(q)+1$ for signs and $B(q)+q$ for ternary
entries. These are exactly the largest widths obtained by applying
only Lemma~\ref{build} from the one-entry detector, even if every split
is allowed. Indeed Graham's digit-sum inequality
\cite[Theorem~3.1]{alloucheStipulanti} gives $B(a+b)\ge B(a)+B(b)+b$ for $a\ge b$.
Substitution shows that all three rules preserve these upper envelopes
on constructed widths. Equality holds for balanced splits since
$B(2u)=2B(u)+u$ and $B(2u+1)=B(u)+B(u+1)+u$. This proves attainability
by induction. The envelopes concern this recursion with this starting
point. They impose no restriction on the actual capacities $E,T$.

\begin{theorem}\label{seeds}
At each of $b=5,6$ the first inequality of Lemma~\ref{build} is strict.
In particular $T(5)=11$ and $T(6)\ge14$. We have
$\beta(Q_{22})\le12$ and $\beta(Q_{27})\le14$. More generally, for
$(b,e)=(5,6)$ or $(6,8)$ and every integer $k\ge0$,
\[
 E(b\,2^k)\ge 2^k(e+bk/2).
\]
\end{theorem}
\begin{proof}
The upper bound $T(5)\le11$ is Theorem~\ref{tern}. For the lower
bounds we use the following two ternary detectors, with signs
denoting unit entries.
\begin{center}
\begin{minipage}{0.31\linewidth}
\begin{verbatim}
+0+--+-+++-
0+-+0---++-
0+--+----+-
+++---+0+-+
-+++-+++-+0
\end{verbatim}
\end{minipage}
\begin{minipage}{0.35\linewidth}
\begin{verbatim}
--++-+0-0--0++
+-+-+-+--+--0-
-----0++0+++++
+--+++0--+0+--
-+++-----+-+++
0--++-0++-+--+
\end{verbatim}
\end{minipage}
\end{center}
Each column doubles the number of subset sums if the sums obtained
by including it are disjoint from those obtained by omitting it.
Starting with $\{0\}$, the check in \texttt{lift.py} gives all
$2^{11}$ and $2^{14}$ distinct sums, respectively. Thus both
matrices are detecting.

The small sign capacities we need are $E(5)=6$, $E(6)=8$ and
$E(8)\ge13$. Appendix~\ref{app:small} gives direct checks.
Thus the first rule of Lemma~\ref{build} gives only ten and thirteen
ternary columns at five and six rows, respectively. Each displayed
matrix exceeds the corresponding width by one.

Using the six-row ternary block with six or eight sign rows gives
$8+14=22$ or $13+14=27$ columns. Finally $T(b)\ge e+b$ at both
seeds. Doubling by the last two inequalities of Lemma~\ref{build}
gives, inductively, the stated sign bound together with
$T(b\,2^k)\ge2^k(e+b+bk/2)$.
\end{proof}

\paragraph{Comparisons and search.}
The extra ternary column saves one landmark in each example.
Combining \cite[Theorem 4.1]{caceres2007} with
\cite[Tables 2 and 3]{luye2022} gives upper bounds of 13 and 15
in dimensions 22 and 27, also listed by Hertz \cite[Table 2]{hertz2020}.
Theorem~\ref{seeds} gives 12 and 14.
More generally, since $e=B(b)+1$, the family in Theorem~\ref{seeds}
exceeds the classical width $B(b2^k)+1$ by $2^k-1$ columns.
We found the two starting matrices by simulated annealing. Their
verification uses only the displayed entries.

\paragraph{Comparison with the sequential lower bound.}
To compare the classical construction with Theorem~\ref{sequential},
express both bounds in terms of the number of columns per row.
The construction of width $B(q)+1$ gives
$2n/q=\log_2 n-\log_2\log_2 n+O(1)$ for the least $q$ with
$B(q)+1\ge n$. Each bit position $j$ contributes
$q/2+O(2^j)$ ones up to $q-1$, so $B(q)=\tfrac q2\log_2 q+O(q)$.
Since $B(q)-B(q-1)=O(\log q)$, $2n/q=\log_2 q+O(1)$ and
$q=\Theta(n/\log n)$. In this range Theorem~\ref{sequential} gives
$2n/q\le\log_2 n+\log_2(\pi/8)+o(1)$. The gap between these estimates
therefore grows like $\log_2\log_2 n$.

\section{Conclusions and open problems}\label{sec:conclusion}
In dimensions 14 through 18 the weighing constructions meet the
lower bounds from enumeration. In dimension 19 the two bounds
differ by one.

\paragraph{Can ten landmarks resolve $Q_{19}$?}
Column deletion gives $\beta(Q_{19})\ge\beta(Q_{18})=10$.
For the upper bound, append a $+1$ column to the ten-row certificate
and duplicate its first row, changing the new entry to $-1$ in the
copy. Subtracting the two measurements determines the new bit,
giving $\beta(Q_{19})\le11$ as in Hertz \cite[Table 2]{hertz2020}.

\paragraph{Can one close the asymptotic gap?}
Theorem~\ref{sequential} leaves a gap of order $\log_2\log_2 n$
in the denominator compared with the construction in
Section~\ref{upper}. Can one reduce this gap by exploiting
dependencies among the columns, or by constructing larger detectors?

\paragraph{Finite Fourier bounds.}
In $Q_{16}$ the closest-pair argument finds two vertices at distance
at most twelve that nine given landmarks fail to distinguish. The Fourier
method bounds the number of unresolved pairs without locating them. Can it alone
exclude nine landmarks in $Q_{16}$?

Can higher-degree harmonics improve the finite bounds, in particular
the interval $13\le\beta(Q_{29})\le15$? The degree-four calculation
at width $792$ gives a gain even when all rows are orthogonal.

\section*{Acknowledgments}
The author thanks Victor S. Miller for discussions of how small row supports reduce the search and for sharing independent MaxSAT data on smaller hypercubes, and Noga Alon and Shahar Maoz for their advice regarding the submission of this work.

\appendix
\small
\section{Ternary detecting matrices and a nonextension theorem}\label{app:paired}

We consider a family of $10\times17$ sign detectors obtained by
pairing rows as in Mow \cite[Theorem 8]{mow}. We show that no member
of this family admits an eighteenth column. Its first six columns repeat the
same five rows twice. In the other eleven columns the differences
between paired rows, divided by two, form a five-row matrix with
entries in $\ternary$. We first classify the ternary matrices needed
for this construction.

There is also a restriction on any ten-row detector with eighteen
columns. Its minimum projective distance is at least three. Otherwise
the two chosen rows agree on at least sixteen columns after a possible
negation. On these columns one row is redundant, leaving a nine-row
detector contrary to Theorem~\ref{thm:main}.

\subsection{Five rows with ternary entries}
The ternary problem is also studied under the name of uniquely
decodable signature codes. Replacing each binary input $x$ by
$2x-\mathbf1$ preserves injectivity. Kulhandjian, D'Amours and
Kulhandjian \cite[Section II]{kulhandjian} report exhaustive results
for three and four rows, giving maxima of five and eight columns
respectively.

\begin{theorem}\label{tern}
A detecting matrix with five rows, ternary entries and binary
inputs has at most eleven columns. Up to permuting rows and columns
and changing their signs, there are thirty such matrices with
eleven columns.
\end{theorem}
\begin{proof}
Encode a column $v$ by $\sum_{i=1}^5 v_i3^{i-1}$. Between $v$ and
$-v$ choose the one with positive encoding. The zero column cannot
occur, leaving $(3^5-1)/2=121$ types. Order
them by decreasing number of nonzeros and then by increasing encoding.
Permuting rows and changing their signs gives $5!\,2^4=1920$
actions on the types. Flipping all five signs has no effect because
we already identify a column with its negative. As in
Section~\ref{sec:bases}, we keep the first sorted list in each orbit.
We first require the list to start with the earliest type having
the same number of nonzero entries as its first column. A permutation
and sign changes can always achieve this. Any symmetry producing a
smaller list must therefore send one of the columns to that first type. Every initial segment of a
canonical list is itself canonical.

The program \texttt{catalogue.rs} performs the orbit test through
six columns and at the target size. For each list of six columns it
tabulates all $3^6$ signed sums, without a balance condition.
New columns must avoid the table, and both the sum and the difference
of any two new columns must avoid it. This gives a graph for the
remaining extension search. When adding a column, test its sum with
every ternary combination of the previously added columns against the
table. A relation can always be oriented to give the newest column
coefficient one. For these comparisons the code uses
$\left|\sum_{i=1}^5v_i13^{5-i}\right|$ for a column up to sign.
The test is exact by Appendix~\ref{app:encoding}, since at most
twelve columns are involved. We skip a list if too few types remain after its last column to reach
the target size. This is why the counts in the second column below
depend on the target.
\begin{center}
\begin{tabular}{rrrr}
\toprule
Target & Six-column lists & Lists before final orbit test & Classes\\
\midrule
11 & 1\,320\,609 & 108 & 30\\
12 & 1\,253\,260 & 0 & 0\\
\bottomrule
\end{tabular}
\end{center}
The catalogue also permits direct testing of all $2^{11}$ subset sums
and all 243 possible additional columns for each listed representative.
A second enumeration, \texttt{alternate.rs}, uses a different type
ordering and stores the signed sums of the first five columns in
base sixteen modulo $2^{20}$. It tests individual signed sums when
appending columns and obtains the same thirty classes starting from
$85\,502$ lists of five columns. For
each comparison the five digits have magnitude at most eleven.
\end{proof}

\subsection{Minimum support of representations}
Every proposed twelfth column $v$ must be a signed sum of some
of the eleven columns of a maximizing matrix $D$. Otherwise we could
append $v$ without creating a relation. For each $v$, find the
fewest columns needed to express it. Let $\rho(D)$ be the largest
of these minima, over all possible $v$. Thus
\[
 \rho(D)=\max_{v\in\ternary^5}\min\{|\operatorname{supp}y|:
                                  y\in\ternary^{11},\ Dy=v\}.
\]
This number is invariant under the stated symmetries.
\begin{corollary}
Among the thirty classes, twelve have $\rho(D)=5$ and eighteen have
$\rho(D)=6$. In particular, any twelfth column causes a relation
using at most seven columns, and this bound is sharp.
\end{corollary}
\begin{proof}
Group all $3^{11}$ coefficient vectors by their image and take the
least support in each of the 243 target groups. The resulting maxima
give the counts above. The script \texttt{blockers.py} supplies
witnesses for all $7\,290$ class--target pairs and a separate integer
feasibility test for a worst target per class. A nonzero relation
must use the added column, as the other eleven detect. Negating the
relation if needed fixes its last coefficient to $-1$.
\end{proof}

\subsection{Nonextension of the paired construction}
\begin{theorem}\label{obstruction}
Let $A$ be any $5\times6$ sign detector and $D$ any $5\times11$
ternary detector. Let $Z\in\ternary^{5\times11}$ be zero wherever
$D$ is nonzero and have entries $\pm1$ wherever $D$ is zero.
Thus $Z+D$ and $Z-D$ both have entries $\pm1$. No sign matrix of the form
\[
 \begin{pmatrix} A&Z+D\\ A&Z-D\end{pmatrix}
\]
can be extended by a single sign column while preserving detection.
\end{theorem}
\begin{proof}
For an input $(a,b)$, subtracting the lower five outputs from the
upper five gives $2Db$. This determines $b$, after which the upper
outputs determine $Aa$ and hence $a$ \cite[Theorem 8]{mow}.

Write the proposed column in two halves $p,q\in\signs^5$. Let
$u=(p+q)/2$ and $v=(p-q)/2$, so the two halves are $u+v$ and $u-v$.
Any relation must use this column, whose coefficient we may take
to be $-1$. Adding and subtracting row pairs shows that the
extension fails exactly when there are ternary coefficient vectors
$x,y$ with
\[
 Dy=v,\qquad Ax=u-Zy .
\]
Reduce $D$ to the catalogue using the same signed row permutation on both halves and
signed permutations of the last eleven old columns. These operations
preserve the family because $A$ and the free entries of $Z$ range
over all choices.

Negate columns of $A$ to make its first row positive, leaving
$2^4=16$ possible columns. Testing the $\binom{16}{6}$
subsets by direct sums leaves $1936$ choices. The thirty choices
of $D$ give $7296$ fills of $Z$ in total. There are $512$ extra
columns up to sign. For each $v$ enumerate all $y$ with $Dy=v$.
For each such $y$ remove the $A$ choices whose ternary sum table
contains $u-Zy$. The programs \texttt{pair18.rs} and
\texttt{independent\_lift.py} find no survivor among the
$7\,232\,028\,672$ trials, counted with repetitions.
\end{proof}
The obstruction applies only to this family. The construction in
Section~\ref{sec:weighing} reaches eighteen columns by a different route.

\subsection{Small sign capacities}\label{app:small}
We verify the sign capacities used in Theorem~\ref{seeds}. Starting at $E(1)=1$, the first two inequalities of Lemma~\ref{build} give widths $2,3,5,6,8,13$ at row counts
$2,3,4,5,6,8$, using balanced splits. To exclude $(q,n)=(5,7),(6,9)$,
flip columns to make the first row positive and encode the other rows
as bits. The columns are distinct points of a $(q-1)$-cube. Their
minimum distance $k$ is one or two, since otherwise disjoint
radius-one balls would require $nq\le2^{q-1}$. By complementing and
permuting bit coordinates a closest pair becomes $0,2^k-1$ in binary.
All other labels are larger by the minimum distance condition.

Enumerate increasing continuations, keeping pair distances at least $k$.
Discard a branch if insufficient labels remain or if the subset sums
of the columns $(1,\text{bits})$ repeat. This last test is equivalent
to the sign test because the first coordinate records cardinality.
For each depth from two onwards, the numbers of prefixes visited,
summed over the two values of $k$, are
\[
 (2,14,56,148,136,0),\qquad
 (2,40,391,2542,11511,26599,12926,0).
\]
Counting a prefix as soon as it passes the subset test gives the
displayed totals. Thus $E(5)=6$ and $E(6)=8$, while the construction above gives $E(8)\ge13$.

\section{Sign certificates and comparison bounds}\label{app:certificates}
The ten rows below resolve $Q_{18}$. The symbols $+$ and $-$ denote
$+1$ and $-1$, respectively. The search is described in
\path{anc/supplement.md}.
\begin{center}
\begin{minipage}{12em}
\begin{verbatim}
------------------
+--+---+--+--+++++
++-+--+-+--++--+-+
----+-++-+-+++--++
+-+-+-+--+++---+++
--++-+-+---+----++
--++----+++++++--+
+++----+--+++++---
+-+++-++-+--+-----
-++----++---+--+++
\end{verbatim}
\end{minipage}
\end{center}
All $262\,144$ distance lists differ. To recover the binary
matrix $B_{17}$ of Section~\ref{sec:weighing}, change row and column
signs to make the first row and third column positive. Delete that
row and column, then replace each remaining sign $s$ by $(1-s)/2$.
Deleting a row may destroy detection, which is why we checked the
binary matrix separately.

\paragraph{Verification by a nonsingular minor.}
For $B_{17}$, nine independent columns allow us to reduce the check
to $3^8$ assignments on the remaining columns. In $B_{17}$ take columns $1,3,5,7,9,11,12,14,15$ (numbered from one) as a square block $P$,
and let $F$ consist of the other columns in increasing order. We have
$\det P=-100$. For a ternary relation $Pu+Fv=0$ write
$R=\operatorname{adj}(P)F$. Multiplying by the adjugate of $P$ gives $100u=Rv$.
The second coordinate
requires
\[
 (41,30,7,-18,14,10,6,-47)v\equiv0\pmod{100}.
\]
Only 61 of the $3^8=6561$ choices of $v$ satisfy this congruence.
For 56 of them $\|Rv\|_\infty=200$, and for four it is 300.
A ternary $u$ has $\|100u\|_\infty\le100$, so all 60 fail.
The remaining choice $v=0$ forces $u=0$.
To obtain $R_{ij}$, replace column $i$
of $P$ by column $j$ of $F$ and take the determinant.
The scripts \texttt{q18/minor.py} and \texttt{q18/verify.py} compute
and check this histogram. Independently, \texttt{lean/Upper18.lean}
verifies the identities, the exclusion of nonzero ternary relations
and the ten landmarks displayed above.

\paragraph{Earlier certificates.}
The supplement also gives the certificates for dimensions 15, 24,
26 and 29 from the preliminary version \cite{cohen}. The verifier checks for a relation by matching opposite ternary
sums from the two halves of each matrix.

\paragraph{Related graph parameters.}
The weighing results of Corollary~\ref{coin} also determine several
graph parameters through the identities of Lu and Ye
\cite[Theorem 3.4 and Lemma 4.2]{luye2022}. The \emph{doubly resolving
number} $\Psi(Q_n)$ is the minimum number of landmarks needed to
identify a vertex even when the same unknown constant is added to
every distance. The \emph{folded cube} $F_n$ identifies each vertex
with its bitwise complement. Using $\Psi(Q_n)=M(n)+1$ and
$\beta(F_n)=\beta(Q_n)$ for odd $n$, we obtain
\[
 \Psi(Q_{15})=\Psi(Q_{16})=\Psi(Q_{17})=10,\qquad \beta(F_{17})=10 .
\]
The best upper bound on $\Psi(Q_{17})$ in their Table~2 is eleven.

\paragraph{Comparison with published bounds.}
The product bound of C\'aceres et al.\ \cite[Theorem 4.1]{caceres2007}
with $Q_1$ and $Q_{n-1}$ gives $\beta(Q_n)\le\Psi(Q_{n-1})$.
Lu and Ye \cite[Table 3]{luye2022} give upper bounds of 14, 14 and
15 on $\Psi$ at dimensions 23, 25 and 28, respectively. This explains
the middle column below. In particular, the bounds at 26 and 29
claimed as improvements in \cite{cohen} already follow from these
published results.
\begin{center}
\begin{tabular}{ccc}
\toprule
Dimension $n$ & Comparison bound & Certified upper bound\\
\midrule
24 & 14 \cite{hertz2020,luye2022} & 13\\
26 & 14 \cite{caceres2007,luye2022} & 14\\
29 & 15 \cite{caceres2007,luye2022} & 15\\
\bottomrule
\end{tabular}
\end{center}

\section{Implementation of the enumeration}\label{app:encoding}

The searches compare many short integer vectors. To see why the
implementation can safely compare integers instead, encode a vector
$(a_0,\ldots,a_{k-1})$ as $\sum_{i=0}^{k-1}a_i b^i$. Suppose two
encodings agree modulo $b^k$ and every coordinate of the difference
has magnitude strictly less than $b$. Reducing modulo $b$ shows that
the first coordinates agree. Subtract them, divide by $b$ and repeat.
All coordinates must agree, even when some are negative.

\paragraph{Generating the agreement blocks.}
The eight coordinates of an augmented column $(1,v)$ are encoded
in base 16 modulo $2^{32}=16^8$. Each comparison in \texttt{all.rs}
involves at most fourteen columns. Thus each coordinate of the
difference has magnitude at most fourteen, below the required limit
of sixteen.

\paragraph{Completing the disagreement block.}
For the two-column test, \texttt{split.rs} encodes vectors in
$\ternary^7$ using base three. Two such vectors differ by at most
two in each coordinate. To decide whether a candidate difference
belongs to $\ternary^7$, the program stores its seven coordinates in
separate bytes, adding 64 to each. A coordinate $a$ is valid exactly
when $63\le64+a\le65$. Subtracting 63 and adding 62 in separate
tests detects a violation by the high bit of the first offending
byte. Here $-6\le a\le6$, so earlier valid bytes cannot borrow
or carry into that byte.

For four or six columns the program compares sums in base eleven,
allowing either overall sign. Each coordinate of the difference has
magnitude at most $\lfloor m/2\rfloor+\lfloor d/2\rfloor\le8$.
For six columns it tests the smaller support limit explicitly.
Both programs compare the full encoded integers when two entries
share a hash-table location.

\paragraph{Search counts.}
For the agreement blocks the search starts from $16\,557$ canonical lists of six columns.
We number them from zero and assign list $j$ to part $j\bmod64$.

For the distant case, Table~\ref{tab:frames} gives the reduction to
41 choices of six rows. Across the 41 graphs there are $41\,883$ vertices, $8\,531\,804$
edges and $467\,587\,134$ triangles. Equivalent matrices can occur
more than once.

For each additional row, the program records one bit per relation, set to one
if that row also gives equal sums on $P$ and $N$. A triangle fails
whenever the three rows have a one in the same position. The
\texttt{complete} mode of \texttt{frames.rs} checks up to the first
$1024$ relations in parallel. Only $2342$ triangles require scanning
further.

\begin{table}[htbp]
\centering
\begin{tabular}{rrrr}
\toprule
Types present & Frame symmetries & Count vectors & Orbits\\
\midrule
8 & 384 & 160 & 7\\
12 & 96 & 447 & 23\\
16 & 3840 & 2319 & 11\\
\bottomrule
\end{tabular}
\caption{Choices of the sixth row for each of the three five-row frames. The final column counts inequivalent choices.}\label{tab:frames}
\end{table}

\section{Calculations and numerical enclosures for the Fourier bounds}\label{app:numeric}
The certificate checks use integers, exact fractions and directed
rounding on rational grids. The floating-point comparisons in the
unit tests are used only as consistency checks.
\subsection{Projected spheres}\label{app:sphere}
We evaluate the two distribution-dependent terms in Section~\ref{sphere}.
Recall that $T$ consists of the first $q$ coordinates of a uniform
point on the sphere of radius $R$ in $\R^D$.
Put $b=(D-q)/2$, $s=D/2$, and let $\psi_0$ denote the logarithmic
derivative of the gamma function. The density and entropy are
\begin{align*}
 p(t)&=\frac{\Gamma(s)}{(\pi R^2)^{q/2}\Gamma(b)}
       (1-\|t\|^2/R^2)^{b-1}\quad(\|t\|<R),\\
 h(T)&=\tfrac q2\ln(\pi R^2)+\ln\frac{\Gamma(b)}{\Gamma(s)}
                 +(b-1)(\psi_0(s)-\psi_0(b)).
\end{align*}
Indeed the direction of a standard Gaussian is uniform, so
$\|T\|^2/R^2$ is a ratio of one chi-square variable to its sum with
an independent one, with degrees of freedom $q,D-q$. This is the
$\operatorname{Beta}(q/2,b)$ law. Differentiate the beta integral in
$b$ to compute the entropy.

By rotational symmetry $\sum T_i$ has the law of $R\sqrt q\,U$, where
$U$ has density $f(u)$ proportional to $(1-u^2)^{(D-3)/2}$ on $(-1,1)$.
Writing $\phi_k=\E\cos(2kR\sqrt q\, U)$ gives
\begin{align}
 \E\ln\cos^2(R\sqrt q\,U)&=-2\ln2+
                2\sum_{k\ge1}\frac{(-1)^{k+1}}{k}\phi_k,\label{logcos}\\
 \phi_k&=\sum_{\ell\ge0}
 \frac{(-k^2 R^2 q)^\ell}{\ell!\,(D/2)_\ell}.\label{cf}
\end{align}
Here $(x)_\ell$ is the rising factorial. Equation~\eqref{cf} follows
from $\E U^{2\ell}=(1/2)_\ell/(D/2)_\ell$. For \eqref{logcos},
expand $2\ln|1+\rho e^{2iz}|-2\ln2$ for $\rho<1$ and let $\rho\uparrow1$.
For $\rho\ge1/2$ the squared modulus is at least $2\cos^2z$, giving
integrable domination. The following bound justifies passage in the series.

\begin{lemma}\label{tail}
For integers $j,K\ge1$ with $D>4j+3$, truncating \eqref{logcos}
after $K$ terms costs at most
\[
 \frac{A_j}{j(4qR^2K^2)^j},\qquad
 A_j=\frac{(2j)!}{j!}\prod_{i=1}^j(D-2i).
\]
\end{lemma}
\begin{proof}
Write $\alpha=(D-3)/2$. To bound the $L^1$ norm of $f^{(2j)}$,
expand $(1-u^2-2uh-h^2)^\alpha$ in $h$. The coefficient of
$h^{2j}$ with $i$ quadratic factors has absolute integral, after
normalizing and multiplying by $(2j)!$, equal to
\[
 \frac{(2j)!\,2^{2j-2i}\Gamma(\alpha+1)}
 {i!(2j-2i)!\,\Gamma(\alpha-2j+i+1)}
 \frac{\mathrm B(j-i+1/2,\alpha-2j+i+1)}
      {\mathrm B(1/2,\alpha+1)}.
\]
Summing for $0\le i\le j$ gives $A_j$ by the gamma recurrence and
$\sum_i 1/(i!(j-i)!)=2^j/j!$. The derivatives through order $2j-1$
vanish at the endpoints. Integrate by parts $2j$ times to get
$|\phi_k|\le A_j/(2kR\sqrt q)^{2j}$, then use the integral test.
\end{proof}

\begin{table}[htbp]
\centering
\begin{tabular}{rrrrr}
\toprule
$q$ & $n$ & $D$ & $10^6R$ & $10^6$ times gap, at least\\
\midrule
59&224&376&852503&3725\\
111&481&814&864307&1609\\
150&688&1364&938940&4318\\
161&748&1360&899911&3337\\
185&881&1531&881137&2704\\
\bottomrule
\end{tabular}
\caption{Projected spheres. The gap is a lower bound on $\ln(2^nP_W)$ for every matrix with $q$ rows and $n$ columns.}\label{tab:project}
\end{table}

\paragraph{Numerical evaluation.}
For Table~\ref{tab:project} take $K=48$ and $j=8$.
In \texttt{ball.py} the terms of \eqref{cf} are summed as fractions
until magnitudes decrease below $2^{-100}$. The alternating remainder
and rounding to that mesh together cost at most $2^{-99}$.
Gamma recurrence reduces the entropy expression to rational numbers
and logarithms, using $\Gamma(1/2)=\sqrt\pi$ and
$\psi_0(1/2)-\psi_0(1)=-2\ln2$ by duplication.
The net coefficient of $\ln\pi$ is negative, so $\pi<355/113$ suffices
(this follows, for example, from eight terms for each arctangent in
$\pi=16\arctan(1/5)-4\arctan(1/239)$ with alternating remainders).
For $1\le x\le2$ use the first 40 odd powers in
$2\operatorname{arctanh}((x-1)/(x+1))$. The omitted sum is below
$2^{-100}$. Binary range reduction and rounding down the mantissa
at this same precision cost at most another $2^{-100}$ in its logarithm.
The signs of the multipliers determine which endpoints to use.

\subsection{Discrete measures}\label{app:grid}
We use base-two logarithms as in Section~\ref{sec:grid}.

\paragraph{Choice of binomial sizes.}
In \eqref{product} take the $m_i$ to differ by at most one.
For fixed $p,q,m_*$ this choice of adjacent
support sizes maximizes the entropy term. Indeed
$H^{(2)}_{k+1}-H^{(2)}_k=I(X_0;X_0+S_k)$, with $X_0$ a fair bit
independent of the sum $S_k$ of $k$ other fair bits. Adding an
independent bit cannot increase this mutual information, by data
processing. Balancing any two sizes differing by at least two therefore
cannot decrease the bound. All witnesses are checked by \texttt{fourier.py}.
For large binomials the program encloses the weights relative to a
central term by the recurrence for consecutive binomial coefficients.
It uses upper weights for the negative log terms, lower weights for the
positive denominator, and charges every omitted term the first omitted
weight bound and the worst possible log at an odd residue.

\paragraph{Biasing the signs.}
For a fixed magnitude vector $x=(x_i)$, let $\sigma_i$ be independent
uniform signs. Given a real even function $f$ on the relevant signed sums,
write
\[
 L(\sigma)=\sum_{j=1}^n f\left(\sum_i x_i\sigma_i W_{ij}\right),
 \qquad \mu=\E f\left(\sum_i x_i\sigma_i\right).
\]
Fix a coordinate $h$ and define $A=\sum_{i\ne h}x_i\sigma_i$,
$R_1=\sum_{i\ne h}x_i$, $V=\sum_{i\ne h}x_i^2$ and
$B_1=|\E[A f(x_h+A)]|$, with $x_i\ge0$.

\begin{lemma}\label{star}
For odd $n$ and $R_1>0$,
\[
 \log_2\E 2^{L(\sigma)}\ge n\mu+
 \max_{0\le\lambda\le1/R_1}(\lambda B_1-\lambda^2 V).
\]
For $R_1=0$ use zero gain.
\end{lemma}
\begin{proof}
Write $\widehat f_{hi}=\E[\sigma_h\sigma_i f(\sum_k x_k\sigma_k)]$.
Changing signs in each column gives
\[
 \E[\sigma_h\sigma_i L]=
   \left(\sum_j W_{hj} W_{ij}\right)\widehat f_{hi}.
\]
The parenthesis is odd. Choose $\epsilon_i\in\signs$ so the product
of $\epsilon_i$ with this expectation is nonnegative. With respect to
the uniform sign law use the density
$D_0=1+\lambda\sum_{i\ne h}x_i\epsilon_i\sigma_h\sigma_i$.
It is nonnegative and has mean one. Therefore
\[
 \E[D_0 L]\ge n\mu+\lambda\sum_{i\ne h} x_i|\widehat f_{hi}|
       \ge n\mu+\lambda B_1.
\]
For the last step condition on $\sigma_h$ and use evenness to obtain
$\sum_{i\ne h}x_i\widehat f_{hi}=\E[A f(x_h+A)]$.

The products $\sigma_h\sigma_i$, $i\ne h$, are independent fair signs.
Thus $D_0-1$ is symmetric with variance $\lambda^2 V$. For $|u|\le1$,
\[
 \tfrac12\big((1+u)\log_2(1+u)+(1-u)\log_2(1-u)\big)\le u^2.
\]
Indeed the even power series has nonnegative coefficients starting
at degree two and summing to one at $u=1$, with $0\log 0=0$.
Consequently $\E[D_0\log_2 D_0]\le\lambda^2V$.
Jensen under this density gives
$\log_2\E 2^L\ge\E[D_0 L]-\E[D_0\log_2D_0]$.
Restricting to $D_0>0$ only decreases the original sum.
\end{proof}

\paragraph{The two grid sums in dimension 29.}
Use $p=32$ and write grid points as $t_i=\pi u_i/(2p)$.
Take the first eleven $u_i$ independently uniform on odd residues
modulo $2p$, the last on even residues. Generate these as
$u_i=\sigma_i x_i+p b_i\bmod 2p$, with independent signs, fair bits
$b_i$, and independent magnitudes as follows. For each odd coordinate
use $1,3,\ldots,15$ with multiplicity two each. For the even one use
$0,2,\ldots,16$ with multiplicity two in the interior and one at
each endpoint. Each list has total mass 16. The random signs account
for reflection modulo $p$ and the bits choose the two lifts.
Only $\delta=p(\sum b_i\bmod2)$ matters to the integrand, since
each $W_{ij}$ is odd.

For each $\delta\in\{0,p\}$ use the even function
\[
 f(s)\le\log_2\cos^2\!\left(\frac{\pi(\delta+s)}{2p}\right)
\]
obtained by downward rounding as described below. The argument $s$ is odd.
We apply Lemma~\ref{star} to the \emph{same rounded function} in both
the mean and the signed coefficient. This avoids any assumption that
pointwise rounding preserves a signed sum. Choose $x_h=\max_i x_i$.
The gain is $B_1^2/(4V)$ if $B_1R_1\le2V$, and
$B_1/R_1-V/R_1^2$ otherwise. Compute both moments by starting at
mass one at zero and, for each remaining $x_i$, adding a copy of the
current counts at each shift $\pm x_i$. The final mass is $2^{11}$.

There are $9\binom{18}{11}=286416$ magnitude lists after sorting the
odd coordinates. Give each list its product multiplicity times the
number of distinct permutations of the odd coordinates. These weights
sum to $16^{12}$. For the adaptive test sum the conditional lower bounds
over both offsets and all lists. For the common-law test the zero-gain
conditional geometric mean, using the exact logarithm, is precisely
$2^{ng(t)}$ in Theorem~\ref{minimax}. Indeed averaging over the signs
of $t$ preserves $\delta$ modulo $2p$. We bound this quantity from
\emph{above}. Both calculations use the same weights and scale $2^{80}$. Table~\ref{tab:grid-sums}
reports the exact integer results from \texttt{orbit.py}.
\begin{table}[ht]
\centering
\begin{tabular}{lr}
\toprule
Calculation & Scaled sum\\
\midrule
Upper bound for scaled $S_G$ & $1254783298751620059756836943872$\\
Detection threshold $2\cdot16^{12}2^{80-29}$ & $1267650600228229401496703205376$\\
Lower bound from Lemma~\ref{star} & $1272274657273988948898106189824$\\
\bottomrule
\end{tabular}
\caption{Grid sums for twelve landmarks in $Q_{29}$, in common units
of $(2\cdot16^{12}2^{80})^{-1}$.}\label{tab:grid-sums}
\end{table}

To interpret the adaptive bound as a single Jensen test for each $W$,
first work on the augmented space of magnitudes, bits and signs.
Group by the ordered magnitudes and offset. Give each group its original
mass times two to the power of its conditional log bound, then normalize.
Within the group keep the conditional bit law and use the sign density
of Lemma~\ref{star}. The entropy chain rule gives the log of the summed
bound. Finally push this test law and the original law to $G$. Relative
entropy cannot increase by the log-sum inequality, and the expected
log integrand is unchanged. This handles duplicate representations,
even when an endpoint permits two different offset labels.

\paragraph{Directed rounding.}
For $p$ a power of two, recursively enclose $\cos(\pi k/p)$ using
reflection and the half-angle identity, rounding square roots outwards
on a $2^{-96}$ mesh by integer square root. Use the lower endpoint in
$\cos^2(\pi k/(2p))=(1+\cos(\pi k/p))/2$. To bound $\log_2$ from below,
normalize the rational argument to $[1,2)$, then square 24 times,
dividing by two and recording a bit each time the value reaches two.
Rounding down at each operation only decreases the represented logarithm.
Discard the remaining nonnegative fraction. This also supplies the
logarithms in \eqref{product}. Floor the mean contribution and optimized
gain separately to multiples of $2^{-24}$. To exponentiate the fractional
bits use successive square roots of two and downward-rounded products
on the $2^{-80}$ mesh. A value below the mesh may be replaced by zero.
For the common-law upper bound take the negative of a lower logarithm
of the reciprocal using the upper cosine endpoint. On the 16 reflected
odd residues the largest difference from the lower logarithm is
$2^{-24}$. Add this error per column, round the mean contribution upward,
and take an upper exponential by reciprocating the positive lower
exponential of the negated argument. All comparisons use integers.

\subsection{Deformed spheres}\label{app:ellipsoid}
We use natural logarithms and the notation of Section~\ref{ellipsoid}.
Let $u$ be the number of rows in a block and let $h$ be the lower
bound on the absolute inner products within that block. We derive the gain over $J_0$ from the bound $f(y)\ge a+By-cy^2$.

For $u\ge2$ take $C$ with zero diagonal and
$C_{ij}=\operatorname{sign} G_{ij}$ off the diagonal. Use $A=\gamma C$
on this block for $0\le\gamma\le\rho/(u-1)$, with zero entries across
blocks and on singleton blocks. The row-sum bound gives the required
operator norm. Put $K=u(u-1)$, write $G_u$ for the principal submatrix,
and let $s=\operatorname{tr}(CG_u)\ge hK$. Since $C^2$ has diagonal
$u-1$ and absolute off-diagonal entries at most $u-2$,
\[
 \operatorname{tr}(C^2G_u)\le nK+(u-2)s.
\]
Moreover $\sum y_j=\operatorname{tr}(AG)/q$ and by Cauchy--Schwarz
$\sum y_j^2\le \operatorname{tr}(A^2G)/q$. This last estimate already
includes the cross terms between blocks. Because $\operatorname{tr} A=0$,
\[
 \ln\det(I-A)\ge -\kappa\operatorname{tr}(A^2),\quad
 \kappa=\sum_{i=2}^{23}\rho^{i-2}/i+\rho^{22}/(24(1-\rho)),
\]
by the series for $\ln(1-x)$. Thus the block contributes at least
\[
 \frac{\gamma Bs-c\gamma^2(nK+(u-2)s)}q
       -\tfrac12\kappa\gamma^2 K
\]
to the gain over $J_0$. With
$P=2c(n+h(u-2))+q\kappa$ take
$\gamma=\min(\rho/(u-1),hB/P)$. Since $B\ge c\gamma(u-2)$ we can
substitute $s=hK$, obtaining the gain
$K\gamma(hB-\gamma P/2)/q$. Write $J$ for $J_0$ plus the minimum of
the sum of these gains over the possible block sizes. A singleton
block contributes zero.

\begin{table}[htbp]
\centering
\begin{tabular}{rrrrrr}
\toprule
$q$ & $n$ & $D$ & $10^6R$ & $10^3\rho$ & $10^6 J$, at least\\
\midrule
12&29&57&883907&210&8925\\
21&61&108&855078&190&11599\\
62&238&399&852700&170&17637\\
90&374&628&858431&160&333\\
140&634&1065&863636&157&6583\\
\bottomrule
\end{tabular}
\caption{Deformed spheres. Each positive value of $J$ excludes $q$ landmarks in dimension $n$.}\label{tab:deform}
\end{table}

\paragraph{Computing the quadratic lower bound.}
In \eqref{logcos} replace $q$ in the argument by $qz$, $z=1-y$.
Take $K=22$, $j=10$ in Lemma~\ref{tail} and charge the tail at
$z=1-\rho$. Sum \eqref{cf} through order 600. At $z=1+\rho$, the sum
of first omitted magnitudes including the Fourier weights bounds all
the alternating remainders. The code checks the decreasing-term
condition at the largest frequency. After combining frequencies round
each coefficient in $z$ down on a $2^{-1024}$ mesh, valid since $z>0$.
Substitute $1-y$ by exact integer Horner steps. In the resulting
polynomial $\sum p_i y^i$ take $B=p_1$ and
$c=-p_2+\sum_{i\ge3}|p_i|\rho^{i-2}$. The constant $a$ is $p_0$
less $2\ln2$ and both tail costs. The implementation is
\texttt{ellipsoid.py}.

\subsection{Harmonic correction}\label{app:harmonic}

\paragraph{An eigenvalue alternative.}

Use the notation of the ellipsoid test. Put $S=(I-A)^{1/2}$ and write
$Sw_j=\sqrt{qz_j}\,v_j$ with $v_j$ a unit vector in the first
$q$ coordinates and $z_j=1-y_j$. Table~\ref{tab:degree} gives the deformation parameter $\rho$.
Take $A=0$ when $\rho=0$. Obtain the polynomial lower envelope
$f(y)\ge a+By-cy^2$ on the wider interval $|y|\le\rho+\alpha(1-\rho)$.
Use this same envelope for the choice of the blocks of $A$ and for
their gain. Write $J_0$ for the undeformed baseline with constant $a$,
and $J$ for this baseline plus the certified block gain.
At width 379 we use the modified gain and entropy estimate below.

If $SGS$ has an eigenvalue $\lambda\ge Ln$, shrink the spherical
coordinates along its unit eigenvector $e$ by $\sqrt{1-\alpha}$ before
applying $S$. This adds $\frac12\ln(1-\alpha)$ to the entropy and
increases each $y_j$ by $\delta_j=\alpha z_j(e\cdot v_j)^2$. Thus
$\sum\delta_j=\alpha\lambda/q$, $\delta_j\le\alpha(1+\rho)$ and
$y_j+\delta_j\le\rho+\alpha(1-\rho)$. The proof of the ellipsoid
bound now gives at least
\[
 J+\tfrac12\ln(1-\alpha)
 +\alpha [B-c(2\rho+\alpha(1+\rho))] Ln/q.
\]
The bracket is checked positive. This shrunk support is contained
in the original ellipsoid.

In the other case we have the operator inequalities
\[
 \sum_j z_j v_jv_j^\top\preceq (Ln/q)I,\qquad
 \sum_j v_jv_j^\top\preceq U I,\quad U=\frac{Ln}{(1-\rho)q}.
\]
Also assume the mean of the $y_j$ is at most
$Y=(1/50+\ell-J_0+cn\rho^2)/(Bn)$, where $\ell$ is the upper bound
on $-\tfrac12\ln\det(I-A)$ from Appendix~\ref{app:ellipsoid}, maximized over
the possible block sizes. Otherwise the first ellipsoid alone yields a
gap of at least $1/50$. Set $Y=0$ when $\rho=0$.

\paragraph{Moments of a spherical harmonic.}

Let $X$ here denote a uniform point on the unit sphere in $\mathbb R^D$.
Use its first $q$ coordinates $X'$ for the query angles $RSX'$.
All tensors below are zero outside the first $q$ coordinates.
For a symmetric trace-free tensor $T$ of order four let
$H(X)=T[X,X,X,X]$. Here trace-free means that contracting any two
indices gives zero. Write $d_m(D)=\prod_{a=0}^{m-1}(D+2a)$.
Then $\mathbb EH=0$ and
$\mathbb EH^2=24\|T\|^2/d_4(D)$ in the Euclidean tensor norm.
Indeed the moment of $2m$ linear forms on the unit sphere is the sum
over pairings of products of inner products divided by $d_m(D)$.
This follows by taking normal vectors, expanding their exponential
moment $\exp(\|s\|^2/2)$ and separating radius and direction.
Internal pairings within a copy of $T$ vanish.

Write $\phi_d(k,z)=\mathbb E\cos(2kR\sqrt{qz}\,X_1)$ in dimension $d$.
For $l=0,\ldots,4$ put
\[
 U_{d,l}(z)=\sum_{k\ge1}
 \frac{2(-1)^{k+1}}{k}(4qR^2 k^2 z)^l\phi_d(k,z).
\]
For a fixed column put $F_j(X)=\ln\cos^2(R\sqrt{qz_j}\,v_j\cdot X)$.
Pairing against the cosine series gives
\[
 \mathbb E[H F_j]=\frac{U_{D+8,2}(z_j)}{d_4(D)}\,T[v_j^4].
\]
Indeed the four tensor indices must all pair with the exponential
indices. Their removal contributes the fourth power of the frequency
divided by $d_4(D)$, leaving the characteristic series in dimension
$D+8$. Likewise
\[
 \frac{\mathbb E[H^2 F_j]}{\mathbb EH^2}-\mathbb EF_j
 = U_{D+8,0}(z_j)-U_{D,0}(z_j)
   +\sum_{l=1}^4 b_l(z_j)\frac{\|T[v_j^l]\|^2}{\|T\|^2},
\]
where $T[v^l]$ contracts $l$ indices against $v$ and
\[
 b_l(z)=\frac{(-1)^l\binom4l}{l!\,d_l(D+8)}
 U_{D+8+2l,l}(z).
\]
In this pairing $4-l$ indices from each copy of $T$ pair across the
copies, in $\binom4l^2(4-l)!$ ways. The other $2l$ indices pair with
the exponential, leaving dimension $D+8+2l$. Dividing by 24 gives
$\binom4l/l!$. These calculations first apply to each frequency by the
absolutely convergent exponential series. For log cosine, use Abel
regularization as in Section~\ref{sphere}. The polynomial weights
are bounded on the sphere and the Fourier tails below are summable.

\paragraph{A direction with a large linear gain.}

Write $P(v)$ for the trace-free projection of $v^{\otimes4}$ in $q$
dimensions. For unit $v,w$,
\[
 \langle P(v),P(w)\rangle=K((v\cdot w)^2),\qquad
 K(s)=s^2-\frac{6s}{q+4}+\frac{3}{(q+2)(q+4)} .
\]
Indeed the homogeneous polynomial
$(v\cdot x)^4-6\|x\|^2(v\cdot x)^2/(q+4)
 +3\|x\|^4/((q+2)(q+4))$ has zero Laplacian and differs from the
fourth power by a multiple of $\|x\|^2$. These are precisely the
trace-free condition and the perpendicular correction.

The verifier bounds $a_j=-U_{D+8,2}(z_j)$ below by a positive affine
function of $y_j$ of negative slope. Its value at $Y$ is $w>0$, so
$\sum a_j\ge nw$. In the space of symmetric trace-free tensors take $T$ in the direction $-\sum a_jP(v_j)$ and
normalize so $\mathbb EH^2=1$. To see that this direction is nonzero,
let $x=\min(3/(q+4),(U-1)/(n-1))$, $m=2x-6/(q+4)$ and
$b=3/((q+2)(q+4))-x^2$. For off-diagonal terms use the tangent
$K(s)\ge b+ms$. Since $m\le0$ and
\[
 \sum_{i\ne j}a_i a_j(v_i\cdot v_j)^2\le (U-1)\sum a_i^2
\]
by $2a_i a_j\le a_i^2+a_j^2$ and the operator bound, the squared norm
of the sum is at least
\[
 C\sum a_i^2+b(\sum a_i)^2\ge n w^2(C+nb),
 \qquad C=K(1)-b+m(U-1).
\]
Both $C\ge0$ and $C+nb>0$ are checked. Therefore
$\mathbb E[H\sum F_j]\ge N=\sqrt{nw^2(C+nb)/(24d_4(D))}$.

For the quadratic term, let $\Delta$ be a lower bound on
$U_{D+8,0}-U_{D,0}$, and let $B_*$ be the sum over $l$ of upper bounds
on $\max(0,-b_l(z)/z)$ on $1-\rho\le z\le1+\rho$.
Contracting further against a unit vector cannot increase the norm.
The weighted operator bound thus gives
\[
 \sum_j \mathbb E[(H^2-1)F_j]\ge n\Delta-B_*Ln/q .
\]

\paragraph{Entropy of the changed law.}

Reweight the sphere by $g=(1+tH)^2/(1+t^2)$ and keep the uniform shifts.
The weight depends only on $X'$, so the same density ratio applies after
projection and the invertible linear map. Write $p$ for the original
projected and transformed density before the shifts. The contribution
from $-\ln p$ at first order vanishes by trace-freeness conditional on
$\|X'\|$. Under weight $H^2$ the squared radius changes from
$\operatorname{Beta}(q/2,(D-q)/2)$ to
$\operatorname{Beta}(q/2+4,(D-q)/2)$ by homogeneity. Differentiating
the beta integral therefore gives
\[
 \mathbb E[(H^2-1)(-\ln p)]
 =D_*=\frac{D-q-2}{2}\sum_{i=0}^3 \frac{2}{D+2i}.
\]

For the entropy penalty, $\mathbb EH^4\le639$. In the pairing expansion
for four copies of $T$, the numbers of edges between opposite pairs
of copies agree, say $a,b,c$ with $a+b+c=4$. Every contraction is at
most $\|T\|^4$ by Cauchy–Schwarz, first grouping two tensors on each
side and then bounding the norm of each partial contraction by the
product of norms. The multiplicity is $(4!)^4/(a!b!c!)^2$. Divide by
$(4!)^2$ and use $d_4(D)^2\le d_8(D)$ to get the sum of the squared
multinomial coefficients, 639. Hence $\mathbb E|H|^3\le\sqrt{639}<26$.
For real $u$, with the continuous value at $-1$,
\[
 (1+u)^2\ln(1+u)^2\le 2u+3u^2+\tfrac23|u|^3.
\]
Integrate the second derivative $6+4\ln|1+u|\le6+4|u|$ twice.
Using $(1+t^2)\ln(1+t^2)\ge t^2$ now gives
$\mathbb E[g\ln g]\le(2t^2+52t^3/3)/(1+t^2)$.
The final lower bound in this branch is
\[
 J+\frac{2tN-t^2(B_*Ln/q-n\Delta-D_*+2+52t/3)}{1+t^2}.
\]

\paragraph{A signed correction at width 379.}

When $n\equiv3\pmod4$, negate rows to give each an even number of
minus signs. Every off-diagonal Gram entry is then $-1$ modulo four.
Let $C$ be the matrix of their signs with zero diagonal. Put
$K_0=q(q-1)$, $R_0=\sum_{i\ne j}|G_{ij}|-K_0$ and $b=\rho/(q-1)$.
Use $A=bC$ and the same upper bound $\ell=\kappa b^2 K_0/2$ for
the entropy loss in the definition of $Y$.
There are at most $R_0/2$ positive ordered entries. Starting with
all negative signs, each such entry affects at most $3(q-2)$ terms
in $\operatorname{tr}(C^3)$ and changes them by at most two each.
Consequently
\[
 \operatorname{tr}(C^3)\le -(q-2)K_0+3(q-2)R_0,\qquad
 \operatorname{tr}(C^2G)\le(n-q+2)K_0+4(q-2)R_0 .
\]
For the second inequality, write $G=nI+C+E$ and use
$\sum_{ij}|E_{ij}|=R_0$ with $|(C^2)_{ij}|\le q-2$ off the diagonal.
Retain the cubic term of the log determinant series, improving
the previous entropy lower bound by at least
$(\rho\operatorname{tr}(A^2)-\operatorname{tr}(A^3))/6$.
The coefficient of $R_0$ in the combined lower bound is
$bB/q-4cb^2(q-2)/q-b^3(q-2)/2$, checked nonnegative. We may therefore use
\[
 J=J_0+K_0 b\big(B-cb(n-q+2)\big)/q-\ell+(2q-3)K_0 b^3/6.
\]

We also bound the signed third moment. Regard
$T_0=-\sum_j a_jP(v_j)$ as a symmetric matrix with two tensor
indices on each side. It vanishes on antisymmetric matrices and on
the identity. On a symmetric traceless matrix $M$,
\[
 P(v)[M,M]=(v^\top Mv)^2-\frac4{q+4}\|Mv\|^2+
             \frac2{(q+2)(q+4)}\|M\|^2
\]
by polarizing the displayed harmonic polynomial.
Thus $\lambda_{\max}(T_0)\le 4U\max_j a_j/(q+4)$.
In the third moment each pair of tensors must be joined by two
edges. The $(4!)^3/(2!)^3=1728$ pairings give
\[
 \mathbb EH^3=
 \frac{1728\,d_4(D)^{3/2}}{24^{3/2}d_6(D)}
 \frac{\operatorname{tr}(T_0^3)}{\|T_0\|^3}
 \le 15\,\frac{\lambda_{\max}(T_0)}{\|T_0\|}\le \tfrac12 .
\]
The norm here is Frobenius. The last inequality uses
$\|T_0\|\ge N\sqrt{24d_4(D)}$ and an upper bound for $\max_j a_j$
from the absolute Taylor coefficients about $y=0$ and the same
remainder estimates as in the numerical evaluation below.

For real $u$ one has
\[
 (1+u)^2\ln(1+u)^2\le 2u+3u^2+\tfrac23u^3+\tfrac18u^4 .
\]
Above $-1$ this follows by Taylor expansion at zero with nonpositive
fourth derivative. For $u=-1-x$, $x>0$, use the tangent estimate
$\ln x\le 2/5+x/4$ at four, since $\ln4<7/5$. The remaining difference
is at least $11/24+5x/2+11x^2/180+x^2(x-8/3)^2/8$. At $-1$ use continuity.
Consequently in the final tilted bound we can replace $52t/3$ by
$t/3+639t^2/8$.

\paragraph{Numerical evaluation.}
For the baseline use the polynomial of Appendix~\ref{app:ellipsoid}.
For each $U_{d,l}$ use $K_0=28$ frequencies and the derivative bound
$A_j(d)$ of the ellipsoid test with $j=14$. Summing absolute tails by
the integral test gives at most
\[
 \frac{A_j(d)}{(j-l)(4qR^2(1-\rho)K_0^2)^{j-l}}.
\]
In each characteristic series retain orders 0 through 850. As in the
ellipsoid test, the first omitted magnitudes at $z=1+\rho$ bound the
remainders. Round combined coefficients in $z$ down on a $2^{-1024}$
mesh and charge the full absolute rounding errors. The factor
$(4qR^2)^l$ is applied after rounding, with $z^l$ included in the
polynomial. Translate to $y=1-z$ exactly. Bound all unused powers by
their absolute coefficients times powers of $\rho$. For the affine
upper bound on $U_{D+8,2}$ check that the quadratic coefficient plus
all higher-order absolute contributions after factoring out $y^2$
is nonpositive. For $b_l(z)/z$ divide the polynomial exactly by $1-y$
and divide its error by $1-\rho$. Square roots for $N$ are rounded
down to multiples of $10^{-10}$ by integer square root.

\begin{table}[htbp]
\centering
\begin{tabular}{rrrrrrrrr}
\toprule
$q$ & $n$ & $D$ & $10^6R$ & $10^3\rho$ & $L$ & $\alpha$ & $t$ & $10^6$ gap, at least\\
\midrule
89&369&620&858564&150&1.33&0.190&0.039&824\\
91&379&637&858974&190&1.313&0.190&0.043&104\\
128&570&958&862917&140&1.37&0.205&0.040&12697\\
159&737&1238&864915&138&1.33&0.195&0.046&2362\\
169&792&1331&865710&0&1.30&0.220&0.050&3225\\
190&909&1527&866632&145&1.32&0.190&0.050&1558\\
\bottomrule
\end{tabular}
\caption{Degree-four correction. The lower bound on $\ln(2^nP_W)$ holds in both eigenvalue cases, as checked by \texttt{harmonic.py}.}\label{tab:degree}
\end{table}

\subsection{Comparison with the paired entropy estimate}\label{app:pairedentropy}

Pad et al.~\cite[Appendix~A]{padCdma} condition on the total input
weight and bound the entropy of two subset counts at a time.
We evaluate their maximized pair term asymptotically. The question
is whether knowing the full weight reduces the entropy per measurement
by a nonvanishing amount beyond the one bit already lost to parity.

Use natural logarithms as in Section~\ref{sec:parity}. For uniform binary input
let $S$ be its weight, and let $U,V$ count ones in two subsets of
the coordinates. With $H_n$ as in \eqref{entropy}, we claim that
\[
 \max H(U,V\mid S)=2(H_n-\ln 2)+o(1),
\]
where the maximum is over both subsets. Indeed, $2U-S$ has entropy
$H_n$ and determines the parity of $S$. Hence
$H(U\mid S)=H(2U-S\mid S)\le H_n-\ln 2$.
The same holds for $V$, giving the upper bound by subadditivity.

For the reverse bound choose the two subsets so that their four
membership classes have sizes differing by at most one. Let
$A,B,C,D$ be the independent counts of ones in these classes,
with $U=A+B$ and $V=A+C$. By the binomial entropy asymptotic,
\[
 H(A,B,C,D)=4H_n-4\ln 2+o(1).
\]
Given $S,U,V$, only $A$ is needed to recover the four counts. Since
\[
 4A=2U+2V-S+(A-B-C+D),
\]
the expected conditional variance of $A$ is at most $n/64$ by
the law of total variance applied to $A-B-C+D$, whose variance is
$n/4$. Adding independent uniform noise on $[-1/2,1/2]$ as in
Section~\ref{sec:parity} and applying Jensen's inequality to the logarithm gives
\[
 H(A\mid S,U,V)\le\tfrac12\ln\bigl(2\pi e(n/64+1/12)\bigr)
 =H_n-2\ln 2+o(1).
\]
Subtracting this conditional entropy and $H(S)=H_n$ from the
four-count entropy gives the matching lower bound
$4H_n-4\ln 2-(H_n-2\ln 2)-H_n+o(1)=2(H_n-\ln 2)+o(1)$.

Thus the paired estimate charges $H_n-\ln 2+o(1)$ per measurement.
The total weight and a possible unpaired row cost only $O(\ln n)$
in all. Since $q\sim 2n/\log_2 n$ at the optimum, this contributes
$o(1)$ per row. The resulting denominator constant is
$\log_2(\pi e/8)$. This comparison concerns the maximized pair
term. It does not require a detecting matrix to attain the maximum
for every pair simultaneously.

\section{Scope of verification}\label{app:replay}
See \texttt{anc/README.md} for reproduction commands. The minor
calculation in Appendix~\ref{app:certificates}, the Fourier bounds and the
two ternary constructions can be checked independently of the search.

For the lower bound in dimension 16, \texttt{reproduce.py} regenerates
the frames and compares the 64 recorded partitions with the totals
in \texttt{records/bases.txt}. Two 64-bit fingerprints per level help
detect discrepancies. Checking the records alone does not repeat
the exhaustive search. A full replay of the 64 parts on Apple silicon
took about 54 minutes with 9 to 13 concurrent processes. The replay
uses the same Rust implementation as the original computation.
For the distant case the two triangle tests share the list of
six-row representatives but use different criteria for resolution.
Running both tests and the minimum-pair calculation together took
about three minutes on an Apple M4 Max.

Lean checks the block equations, the extension and row tests,
the binary-to-sign construction, the argument about initial columns
and the integer encodings in bases three, eleven and sixteen.
It verifies the three Walsh multiplicity lists under the stated
equations. Lean also proves the closest-pair reduction and the existence
of the orthogonal frame in the distant case. It excludes minimum
projective distance eight. The theorem \texttt{Cube.exact\_of\_cases}
derives the three exact values in dimensions 16 through 18 conditional
on the exclusions for distances zero through six and for distance
seven. The canonical enumeration, sixth-row orbit coverage and
exhaustive searches that complete the proof remain external to Lean.

Lean verifies the ten-landmark upper bounds in dimensions sixteen through
eighteen, the failure of all extensions of one thirteen-column block,
and the support upper bounds for all thirty listed ternary matrices.
Z3 excludes shorter representations for thirty selected targets.

\section{Optimal sampling for the Fourier bound}\label{app:limit}
\subsection{The common law and its asymptotic value}
We prove Theorem~\ref{thm:common} in a slightly wider range.
Throughout this appendix $B$ denotes a normalization, distinct from
the Taylor coefficient in Section~\ref{sec:fourier}. Set
\[
 g(t)=\E_{\varepsilon}\ln\cos^2(\varepsilon\cdot t),\qquad
 S=\int e^{ng(t)}\,d\mu(t),
\]
where $\varepsilon$ is uniform on $\signs^q$ and $e^{-\infty}=0$.
Write $J=J_\mu$.
For every positive $q,n$ the continuous minimax value is
$\sup_p\min_W J(p,W)=\ln S$. Put $B=2^{q-1}(\pi n)^{-q/2}$
and $r=q/n$. Uniformly for
$|q\ln n/(2n\ln 2)-1|\le 1/100$ as $n\to\infty$,
\[
 \frac1q\ln(S/B)=
 -\frac r8-\frac{r^2}{48}-\frac{r^3}{64}+O(r^4).
\]
The same expansion bounds $(\sup_p\min_W J(p,W)-\ln B)/q$
from above on every uniform
product grid $t_i=\pi(k_i+\theta_i)/m$, $0\le k_i<m$, $m>n$,
with arbitrary offsets. Here $J$ is computed relative to uniform grid probability
with the same order of play. The grid assertion is one-sided,
even if zeros of $F_W$ occur on the grid.
The absolute log error $O(qr^4)$
can grow without bound. The expansion does not identify a bounded
additive term in $\ln S$.
\paragraph{Reduction to one integral.}
Averaging $J$ over uniform independent row sign changes of any one
matrix replaces $\ln F_W$ by $ng$. Since the row signs are independent, each flipped column is uniform
on the sign vectors, regardless of dependence between columns.
The Gibbs variational principle
\cite[Lemma 23]{gibbsPrinciple} then bounds
the minimum by $\ln S$, also on a grid with the integral replaced
by the corresponding average. For $S>0$ the gap between $\ln S$ and
the averaged objective is the relative entropy with respect to the
density $e^{ng}/S$. If $S=0$, the averaged objective is $-\infty$. In the continuous case
$p=e^{ng}/S$ is sign invariant and attains this value for every matrix.
Indeed $S>0$ by continuity near zero, the density is bounded, and
each log cosine is integrable for uniform torus measure.
This is the continuous counterpart of the finite minimax calculation
in Theorem~\ref{minimax}. The averaging upper bound only needs the comparison
class to contain one complete orbit of row sign changes.

\paragraph{Localization.}
Write $C=\prod_i\cos(2t_i)$ and $D=\prod_i\cos(4t_i)$.
For $Y=\cos^2(\varepsilon\cdot t)$ direct expansion gives
\[
 \E Y=(1+C)/2,\qquad \operatorname{Var}Y=(1+D-2C^2)/8.
\]
Since $(\ln y)''\le-1$ for $0<y\le1$,
\[
 g\le\ln((1+C)/2)-\tfrac12\operatorname{Var}Y.
\]
This strict variance loss matters. The first term alone would leave a
background of order $2^{-n}$, precisely the detection threshold.

For $b=2,4$, let $x_i$ be the signed distance from $t_i$ to the nearest
multiple of $\pi/b$. The inequality $|\cos(bt_i)|\le e^{-b^2x_i^2/2}$
follows by integrating $\tan u\ge u$ on $[0,\pi/2)$.
Thus a product with modulus above $n^{-2}$ lies in a union of $b^q$
balls of squared radius at most $4\ln n/b^2$. Their total normalized
volume is at most
\[
 \left(\frac{8e\ln n}{\pi q}\right)^{q/2}
 =\exp(-\tfrac q2\ln n+O(q\ln\ln n)).
\]
Here we use the unit ball volume bound $(2\pi e/q)^{q/2}$.
The same estimate holds on the grids by surrounding each point with
its cell, enlarging the radius by at most $\pi\sqrt q/m$.

Where $|C|\le n^{-2}$ and $|D|\le1/2$, the variance exceeds $1/20$
for large $n$. Where $|C|\le n^{-2}$ and $|D|>1/2$, use the volume
bound and $g\le-\ln 2+n^{-2}$. On $|C|>n^{-2}$ use the same volume
bound. Unless $C>0$ and $R=\sum x_i^2\le\delta_0$ for $b=2$, with
$\delta_0>0$ a small fixed constant, we have
$g\le\ln((1+e^{-2\delta_0})/2)<0$.
Thus the discarded integral is $O(Be^{-cn})$ for an absolute $c>0$ and sufficiently large $n$.
Indeed the exceptional volume bound is at most
$B\exp(O(q\ln\ln n))=B\exp(o(n))$ and is multiplied by
an exponentially small bound for the integrand. In the bulk,
$ng\le -n\ln2-n/40+O(1/n)$ while
$\ln B\ge-1.01n\ln2-O(1)$, leaving a strict margin.
The remaining regions have centers $(\pi/2)b'$ for even-weight binary
$b'$, and each gives the same local function $g(x)$.
In fact $C>0$ means that an even number of coordinates have a
nearest center at $\pi/2$ modulo $\pi$. Such a shift changes each
signed sum by a multiple of $\pi$. We take $\delta_0<(\pi/4)^2$
so these neighborhoods are disjoint.

\paragraph{Local upper bound.}
For sufficiently small $\delta_0$, the mean bound gives $g\le-R/2$.
On $R>Kr$ the contribution per center, before normalization by $\pi^q$,
is bounded by $e^{-Kq/4}(4\pi/n)^{q/2}$, by keeping half the Gaussian
exponent for integration. Fix $K=16$. This is exponentially smaller
in $q$ than $(\pi/n)^{q/2}$. The grid analogue follows from the
one-dimensional sum estimate below.

Put $U=\sum_i x_i^4$ and
$f(R)=R+R^2/2+2R^3/3+17R^4/12$.
Uniformly for $R\le Kr$,
\[
 g(x)\le -f(R)+O(U+R^5).
\]
Indeed $-\ln\cos^2 z$ is bounded below on the real line by
$z^2+z^4/6+2z^6/45+17z^8/1260-C_0|z|^{10}$ for a fixed $C_0$,
by Taylor expansion near zero and nonnegativity elsewhere.
For $2\le j\le5$ the even moment of $\varepsilon\cdot x$ is at most
$(2j-1)!!R^j$ and differs from this Gaussian moment by
$O_j(UR^{j-2})$. In the multinomial expansion only even multiplicities
survive, and the discrepancy requires at least one index to occur
four times. Summing over that index gives the factor $U$.

Set $v=1-r/2$, $u=rv/2$, $a=f'(u)$. Convexity gives
$f(R)\ge f(u)+a(R-u)$. We integrate the nonnegative majorant over the enclosing box.
Only on the ball do we need it to dominate the integrand.
The resulting bound per center is
\[
 e^{n(au-f(u))+O(nr^5)}
 \left(\int_{-\sqrt{Kr}}^{\sqrt{Kr}}e^{-na x^2+C_1nx^4}\,d x\right)^q .
\]
The integral is at most $\sqrt{\pi/(na)}(1+O(1/n))$.
Indeed $C_1x^2\le a/2$ for large $n$, so the excess over the Gaussian
is bounded by the integral of $C_1nx^4e^{-na x^2/2}$.
The truncated integrand is unimodal for large $n$. Its mesh sum
times the mesh width differs from the integral by $O(1/m)$ by bounded
variation, uniformly in the offset. This costs $O(q/\sqrt n)=o(qr^4)$
in the logarithm. The same estimate applies to the preceding Gaussian
tail bound.

With $B=2^{q-1}(\pi n)^{-q/2}$, summing over centers now gives
\[
 \ln S\le\ln B+q\left(\frac{au-f(u)}r-\frac12\ln a+O(r^4)\right).
\]
The discarded terms are negligible relative to $B$ times the
exponential of the displayed $o(q)$ correction. All errors are
uniform in the stated window since $r$ is comparable to $1/\ln n$.

\paragraph{Matching lower bound on the torus.}
As in the proof of Theorem~\ref{binary}, set $v=1-r/2$.
Take independent Gaussian coordinates of
variance $v/(2n)$, conditioned on $|t_i|<\pi/4$ for all $i$ and
mixed equally over the even translates. Conditioning changes its
entropy by $O(qe^{-cn})$ before mixing. Since the log integrand is
nonpositive, restricting to the box loses at most the normalization
factor in the lower bound for its expectation. Explicitly, for
$L\le0$ and conditioning event $E$,
$\E[L\mid E]\ge \E[L]/\Pr(E)$. Here
$\Pr(E)=1-O(qe^{-cn})$ and the one-coordinate Gaussian entropy
error is exponentially small by integration of the Gaussian tail. Before truncation
$\varepsilon\cdot t$ is normal of variance $u$. Hence its expected log cosine
squared is $-f(u)+O(u^5)$. Taylor expansion on $[-1/2,1/2]$ gives
this error, and the remaining integral is exponentially small in $1/u$
by summing the Gaussian supremum over successive unit intervals
against the locally integrable periodic log singularities. Since $u$ is of order $1/\ln n$, this tail is
$o(r^j)$ for every fixed $j$, even though it need only decay
polynomially in $n$. Jensen gives
\[
 \ln S\ge\ln B+q\left(\frac{1+\ln v}{2}-\frac{f(u)}r+O(r^4)\right).
\]
The upper and lower brackets differ, before errors, by
$(av-1-\ln(av))/2=O(r^6)$ since $av=1+O(r^3)$.
Expanding the lower bracket gives $-r/8-r^2/48-r^3/64+O(r^4)$,
as claimed. \hfill$\square$

\subsection{Integration rules and higher terms}
\paragraph{Arbitrary positive integration rules.}
The upper bound on the Jensen objective also holds for any probability measure $\nu$ whose
nonconstant Fourier coefficients vanish throughout the frequency
box $\|k\|_\infty\le n$, using characters $e^{2ik\cdot t}$.
Call such a measure \emph{exact on the frequency box}.
For this extension replace $\mu$ by $\nu$ in the definition of $J_\mu$.
The class includes the shifted product grids above and allows
dependence between the coordinates. Exactness on this
box implies exactness for $F_W$ by expansion. Exactness only on the
functions $F_W$ is a weaker hypothesis and is not assumed to imply
box exactness.

To prove this, let $X\sim\nu$ and independently draw $Z$ with independent
coordinates of density
\[
 K_n(z)=\frac1{n+1}\left|\sum_{j=0}^n e^{2ijz}\right|^2
\]
relative to uniform probability on the circle of length $\pi$.
Then $X+Z$ is exactly uniform because of the Fourier support of the
kernel. On the centered interval $|z|\le\pi/2$ the geometric sum
gives $K_n(z)\le\pi^2/(4(n+1)z^2)$. With $h=n^{-3/4}$,
\[
 \Pr(\|Z\|_\infty\le h)\ge(1-O(n^{-1/4}))^q.
\]
For each bounded nonnegative upper semicontinuous majorant $L$ used here, its
integral against $\nu$ is bounded by
\[
 e^{O(qn^{-1/4})}\int\sup_{\|z\|_\infty\le h}L(t-z)\,d\mu(t).
\]
The supremum is upper semicontinuous by compactness of the shift box.
We take closed balls and include endpoints in all truncated factors.
For the ball-volume estimates this increases radii by at most
$h\sqrt q=o(1)$. For either product of one-variable Gaussian
majorants in the proof (including the truncated quartic perturbation),
taking the supremum separately in each coordinate increases the
one-dimensional integral by at most $2h$ in unnormalized length,
since the functions are even, unimodal and bounded by one.
This gives a logarithmic cost $O(q n^{-1/4})=o(qr^4)$.
One applies these estimates separately on each region, using the
constant bound for the bulk, the ball indicators for the exceptional
products and the sums of local majorants for the remaining regions.
This proves the assertion without a tensor product assumption on $\nu$.

\paragraph{Expansion at any fixed order.}
For an integer $L\ge2$, let $c_j$ be the coefficient of $z^{2j}$
in $-\ln\cos^2 z$, and put
$f_L(u)=\sum_{j=1}^L c_j(2j-1)!!\,u^j$.
Choose $v$ near one by $v f_L'(rv/2)=1$.
This analytic branch exists by the implicit function theorem at
$(r,v)=(0,1)$. With $u=rv/2$, one has
\[
 \ln S=\ln B+
 q\left(\frac{1+\ln v}{2}-\frac{f_L(u)}{r}+O_L(r^L)\right).
\]
Indeed the local remainder becomes $O_L(U+R^{L+1})$ by the very
same moment comparison. The polynomial is convex near zero since
$f_L''(0)=1$. The tangent bound and the Gaussian lower bound now
agree exactly in their main terms. Both truncation errors are
$O_L(nr^{L+1})$, and the smoothing error is smaller for each fixed
$L$. This is an asymptotic expansion to arbitrary fixed order, with
no convergence claim as $L$ increases. For example the next term
in the positive correction subtracted from $\ln B$ is
$43r^4/1920$. Indeed the tenth moment adds $(62/15)u^5$ to
$f_4(u)$, and the solution for $L=5$ has
$v=1-r/2-r^3/12+O(r^4)$.

\paragraph{Computing the coefficients.}
For $D=f_L'$ write $uD(u)=r/2$. The derivative of the positive
correction $A=f_L(u)/r-(1+\ln v)/2$ is $1/(2r)-f_L(u)/r^2$
by stationarity. Thus for $1\le j<L$, Lagrange inversion gives
\[
 [r^j]A=-\frac{[z^j]D(z)^{-j}}{j(j+1)2^{j+1}} .
\]
This offers an independent rational calculation of the displayed
coefficients from the recurrence for the Taylor series of $\tan z$.

\subsection{Proof of Theorem~\ref{thm:gram}}
The Walsh matrix of order $b=2^m$ has entries
$(-1)^{a\cdot x}$ for $a,x\in\mathbb F_2^m$. Its rows are orthogonal.
Selecting any $q<b$ rows and reversing any of their signs therefore
leaves the Gram matrix equal to $bI_q$. To retain this freedom when
$n$ is arbitrary, we use several blocks of width $b$ and fix the
remaining columns.
Suppose $q\sim 2n\ln 2/\ln n$. Let $k\ge1$ be integral with $k^2\ln n=o(q)$.
Restrict the comparison class to matrices that annihilate no nonzero
ternary vector of support at most $k$. A strategy chooses one
probability measure $\nu$ exact on the frequency box and one sampling density relative
to it as functions only of $n,q$ and the labelled row Gram matrix.
Its worst-case Jensen lower bound on $\ln P_W$ over this class is
at most
\[
 -\tfrac q2\ln(\pi n/4)+o(q).
\]
The error is uniform in the strategy. The examples below pass the
specified screening but always have a relation of support in $(q,2q]$.
Unlike the all-orders calculation for a common law, this assertion
concerns only the denominator constant.

\emph{Proof.}
Take the smallest power of two $b>q$, so $q<b\le2q$.
Write $n=N+s$, where $N=b\lfloor n/b\rfloor$ and $0\le s<b$.
For the first $N$ columns concatenate independent blocks of width $b$.
In each block sample $q$ distinct rows of the Walsh matrix uniformly
without replacement and give each row an independent fair sign.
Append a $q$ by $s$ matrix $R$ of independent fair signs.
Every realization has Gram matrix $NI_q+RR^\top$.

For any fixed nonzero ternary vector of support at most $k$ meeting
a full block, choose any such block and freeze the others and the
remainder. If its
restriction to the chosen block has support $j$, the proportion of
Walsh rows having nonzero inner product with that restriction is
at least $1/j$. Indeed the inner product with a uniform Walsh row has
second moment $j$ by column orthogonality and magnitude at most $j$. For any specified
target vector the probability the block produces that target
is at most $\E\,2^{-H}$, where $H$ counts those nonzero inner
products among the sampled rows. Indeed each such inner product
requires one specified row sign or cannot attain its target at all.
If $p_0$ denotes the population proportion of nonzero inner products,
\[
 \E\,2^{-H}\le(1-p_0/2)^q\le e^{-q/(2k)}.
\]
For the first inequality assign population weights $1/2$ and $1$
to nonzero and zero rows respectively. The average product of $q$
distinct weights is at most the $q$th power of the mean by Maclaurin's
inequality. Equivalently, replacing any two weights by their average
cannot decrease the elementary symmetric sum, as can be seen by
grouping terms containing both, one or neither of the two weights.
Repeatedly averaging a largest and a smallest weight converges to the
constant population by the decrease in the sum of squared deviations.
For a vector supported wholly in $R$, exposing one nonzero coordinate
last bounds the probability by $2^{-q}$.
The union bound gives failure probability at most
$\eta=k(2n)^k e^{-q/(2k)}$, which is $o(n^{-A})$ for every fixed $A$.

Fix a realization of $R$ for which the conditional failure probability
is at most $\eta$. The Gram matrix, the integration rule and the
sampling law are now fixed. Before conditioning the full blocks on
success, each individual column in those blocks is a uniform sign
vector. After conditioning, logarithmic singularities require care.
Use
\[
 \ell_n(z)=\ln\frac{\cos^2 z+n^{-3}}{1+n^{-3}},\qquad
 g_n(t)=\E_\varepsilon\ell_n(\varepsilon\cdot t).
\]
This is a majorant of $\ln\cos^2 z$ between $-4\ln n$ and zero for
large $n$. Dropping the last $s$ nonpositive log factors and conditioning
on success, the mean log integrand at each $t$ is at most
$N g_n(t)+4N\eta\ln n$. Indeed for a column term $Z$ replaced
by its bounded majorant $\ell_n$ and success event $E$,
$\E[Z\mid E]\le \E[Z\mathbf1_E]\le \E Z+4\eta\ln n$
since $Z\le0$. Averaging the Jensen objectives and applying
the entropy inequality bounds their minimum by
\[
 \ln\int e^{Ng_n(t)}\,d\nu(t)+4N\eta\ln n.
\]
Since $n-N<2q=o(n)$ we have $q\sim 2N\ln 2/\ln N$.
The localization proof applies with $N$ in place of $n$.
Indeed $(Y+n^{-3})/(1+n^{-3})$ changes the mean by at most $n^{-3}$
and divides the variance by $(1+n^{-3})^2$. Thus the fixed losses
away from the even centers persist. Near each such center the mean
bound alone gives $g_n\le -R_0+O(R_0^2+n^{-3})$, where $R_0$ is
squared distance to the center. For $R_0\le Kq/N$ the quadratic
error in the exponent is $O(q^2/N)=o(q)$. Outside that ball and
within the small fixed neighborhood use $g_n\le-R_0/2+O(n^{-3})$, which costs $o(1)$ in the exponent.
The smoothing proof applies since $\nu$ is exact on the frequency box through $n\ge N$.
Consequently the log integral is at most
$-\ln2-(q/2)\ln(\pi N/4)+o(q)$. Replacing $N$ by $n$ costs
$O(q^2/n)=o(q)$, proving the claim. \hfill$\square$

Each full block still has an unused Walsh row, giving a ternary
relation of support $b$ after extension by zeros. These examples are
known non-detectors. The obstruction is to a \emph{single} Jensen
estimate selected from the labelled Gram matrix, even after the stated
short-relation screening. It does not apply to methods that first
recognize and discard these blocks, or canonicalize rows using
information beyond pairwise distances.

\subsection{The size of the excess for random matrices}
Write $P_W=\Prob(WX=WY)$ for independent uniform binary inputs $X,Y$.
A detector has $2^nP_W-1=0$. Here we ask how close a matrix can come
to this threshold when the number of rows is just above the
asymptotic Fourier bound.

For any fixed $\delta>0$ (errors here may depend on $\delta$) and
$q=\lfloor2n\ln2/(\ln(\pi n/4)-\delta)\rfloor$, there exist sign
matrices satisfying
\[
 2^nP_W-1 \le \exp\{-\delta q/2+o(q)\}.
\]
We can also require every unresolved pair to differ in more
than $n/5$ coordinates. Start with independent random signs. If two binary inputs differ in $k$
positions, a random row ties them with probability
$p_k=2^{-k}\binom{k}{k/2}$ for even $k$, and zero for odd $k$.
This gives the sum in Pad et al.~\cite[Theorem 7]{padCdma}
with the diagonal term removed,
\[
 \E_W(2^nP_W-1)=\sum_{k=1}^n\binom nk p_k^q.
\]
The terms $k\le n/(\ln n)^2$ total at most $2^{-q}e^{o(q)}$
by the binomial sum estimate and $p_k\le1/2$.
For larger $k$ outside $|k-n/2|\le n/(\ln n)^{1/4}$,
the bound $p_k=O((\ln n)/\sqrt n)$ and the binomial tail estimate
give at most
\[
 \exp\{-2n/\sqrt{\ln n}+O(q\ln\ln n)\}=\exp\{-\omega(q)\}.
\]
On the central interval, Stirling's formula gives
$p_k=(1+o(1))\sqrt{4/(\pi n)}$ uniformly for even $k$.
The even central binomial coefficients sum to $(1+o(1))2^{n-1}$,
so this contribution is $\exp\{-\delta q/2+o(q)\}$. The $k=2$ term is $\binom n2 2^{-q}$.
Consequently the unconditional log mean divided by $q$ tends to
$-\min(\ln 2,\delta/2)$.

To remove the possible contribution from small $k$, we bound the
probability of \emph{any} short relation. There are at most
$\binom nk 2^k$ ternary vectors of support $k$, each annihilated with
probability $p_k^q$. Up to $n/(\ln n)^2$ the union bound gives
$2^{-q}e^{o(q)}$. From there through $n/5$ it gives
\[
 \exp\{n(H(1/5)+(\ln 2)/5-\ln 2)+o(n)\}=o(1),
\]
where $H(x)=-x\ln x-(1-x)\ln(1-x)$ and $H(1/5)+(\ln 2)/5
<\ln 2$. Condition on the absence of these relations.
The conditional mean contribution from $k>n/5$ is at most the unconditional mean for those terms times
a factor $1+o(1)$. Some matrix therefore has the stated properties.
By the same proof any fixed fraction $\alpha$ with $0<\alpha<1/2$
and $H(\alpha)+\alpha\ln2<\ln2$ can replace $1/5$.

Thus any proof improving the denominator constant by a fixed amount
via a uniform excess over the collision threshold must be sensitive
to exponentially small relative excesses in $q$. This does not rule
out a structural argument. Even a tiny positive excess would suffice.

\section{Finite estimates for the sequential input law}\label{app:sequential}
\begin{proof}[Proof of Theorem~\ref{spectral}]
Use the sequential rule of Theorem~\ref{sequential} with $A=WW^\top$.
The identities \eqref{tel}, \eqref{det} and \eqref{ideal} hold for
every positive definite $S$, as their derivations show.
Take $S$ diagonal in an orthonormal eigenbasis of $A$ with eigenvalues
$n\max(a,b\lambda_j)$. Thus $S\succeq anI$ and $S\succeq bA$.
We have $h_i\le d$. Write $\ell_i=w_i^\top M_0 w_i$.
Keeping the initial term in \eqref{tel} gives
\[
 v_i=\sum_{j<i}(w_i^\top M_j w_j)^2
 \le(1+d)\left(\frac{h_i}{1+h_i}-\ell_i\right)
 \le V_i:=d-(1+d)\ell_i\le d .
\]
Here $w_i^\top M_{i-1}w_i=h_i/(1+h_i)$.
The martingale differences are orthogonal, so
$\E u_i^2\le v_i$ and $\E m_i^2\le v_i\le d$.
Using $\E\xi_j^2=1-\E m_j^2$ also gives $\E u_i^2\ge(1-d)v_i$.

Write $D$ for the one-sign entropy deficit function previously
denoted by $d(m)$.
The clipping error $e_i$ is determined before sign $i$ is drawn.
Since $WY=\sum_j SM_jw_j\xi_j$, conditioning gives
\[
 \E (WY)^\top S^{-1}We
 =\sum_i\E\left[e_i\sum_{j<i} w_i^\top M_jw_j\,\xi_j\right]
 =-\sum_i\E e_i u_i .
\]
Also $\E\xi_i^2=1-\E m_i^2$. Keeping this equality in
\eqref{ideal} and using $\norm{We}^2\le b^{-1}\|e\|_2^2$, we get
\[
 n\ln2-H(X)+\tfrac12\E\norm{WX}^2
 \le\tfrac12\sum_i h_i+\sum_i\E R_i,\qquad
 R_i=D(m_i)-\tfrac{1+h_i}2m_i^2+\tfrac{1+b^{-1}}2 e_i^2 .
\]
Indeed $-u_i^2/2-e_i u_i=-m_i^2/2+e_i^2/2$.

For $x\ge0$ write $y=\min(x,1)$ and set
\[
 g(x)=D(y)-y^2/2+\tfrac9{40}(x^2-y^2)+\tfrac{13}6(x-y)^2,\quad x\ge0 .
\]
The joint error $R_i$ above satisfies $R_i\le g(|u_i|)-h_i u_i^2/2$
by $h_i\le0.45$. The scalar estimate proved below applies since
$\E e^{z u_i}\le e^{z^2v_i/2}$ for all real $z$. It gives
$\E g(|u_i|)\le c v_i^2$. Thus $\E R_i\le c v_i^2-kh_i v_i$.

At fixed $\ell=\ell_i$, put $\phi(v)=(1-\ell-v/(1+d))^{-1}-1$.
We have $h_i\ge \phi(v_i)$ and $\phi(V_i)=d$.
On $[0,V_i]$ the second derivative of $cv^2-kv\phi(v)$ is
\[
 2c-\frac{(1-d)(1-\ell)}{(1+d)(1-\ell-v/(1+d))^3}
 \ge 2c-(1-d)(1+d)^2>0.
\]
The maximum is at an endpoint, giving $\E R_i\le f(V_i)$.

Let $p_{ij}$ be the squared projection of $w_i$ on eigenvector $j$
divided by $q$. Then $\sum_j p_{ij}=1$, $\sum_i p_{ij}=\lambda_j/r$
and $\ell_i=\sum_j p_{ij}r/T_j$. Convexity of $f$ on the whole line
therefore gives
\[
 \sum_i\E R_i\le\sum_j\frac{\lambda_j}{r}
 f\left(d-\frac{(1+d)r}{T_j}\right).
\]
For the determinant remainder use
$(1+h)(h-\ln(1+h))/2\le h^2(1/4+h/12)$ for $h\ge0$.
This follows by expanding to third order with nonpositive fourth
derivative. Since $h_i^2\le q\|M_iw_i\|^2$, \eqref{tel} yields
\[
 \tfrac12\sum_i (h_i-\ln(1+h_i))
 \le q(1/4+d/12)\tr(S^{-1}-M_0)
 = C\sum_j(1/s_j-1/T_j).
\]
Combine the joint error identity with \eqref{out} and \eqref{det},
using $\tr S^{-1}\le q/(an)$. Finally $\sum_j\lambda_j=q$
and all eigenvalues are nonnegative, proving the affine criterion.
\end{proof}

\paragraph{Scalar estimate.}
Suppose $\E e^{zU}\le e^{vz^2/2}$ for all real $z$, $0\le v\le0.45$.
We prove $\E g(|U|)\le0.81v^2$. The case $v=0$ is immediate.
For $0<v\le0.08$, put $t=x/\sqrt v$.
For $x\le1$, $g(x)\le x^4/12+0.11x^6$ by the entropy series.
The terms of degrees four and six of $\cosh(2t)-1$
alone give
\[
 g(x)/v^2\le0.81(\cosh(2t)-1)/(e^2-1).
\]
For $x>1$, $g(x)/x^4\le0.1932+0.225/4+(13/6)/16<0.386$
by maximizing $(x^2-1)/x^4$ and $(x-1)^2/x^4$ separately.
Use powers four through twelve in the same inequality and
$t^2\ge12.5$. Expectations give the claim.

For larger $v$, choose $K$ according to the interval $[l,u]$
containing $v$. The triples $(100l,100u,K)$ are
\[
 (8,15,20),\ (15,18,13),\ (18,22,8),\ (22,27,6.5),\
 (27,35,5.25),\ (35,45,4).
\]
On $[l,u]$, $(e^{Kv}-1)/v^2$ is convex by its power series.
Bound it by the larger endpoint value $B$, rounding exponentials
up by summing through degree 20 and adding twice term 21.
The following rational checks prove $Bg(x)\le0.81(\cosh(\sqrt{2K}x)-1)$.
Use $\ln2<0.6932$, retain the entropy series through power 28 and
bound later terms by $x^{30}$ times the remaining coefficient sum
for $x\le1$. This gives a nondecreasing upper bound $g_+$.
Use the positive series for $\cosh-1$ through degree 24 on the right.
Compare $g_+$ at the upper endpoint with the truncated series at
the lower endpoint on intervals of length $1/500$ from $1/4$ to 3.
Below $1/4$ use monotonicity of $g_+(x)/x^2$ and the quadratic term.
Above 3 use $g(x)\le3x^2$ and monotonicity of the truncated series
divided by $x^2$. The checks are in \texttt{finite\_scalar.py}.
Taking expectations and using
$\E\cosh(\sqrt{2K}U)\le e^{Kv}$ proves the estimate.

\paragraph{Certifying an affine majorant.}
For each row $(n,q,100a,1000m)$ in \path{anc/entropy/witness.csv}, the verifier
compares $L(\lambda)$ with the left side of the theorem plus
$m(\lambda-1)$. It splits at $a/b$ if that point is interior.
On either piece $\lambda f(d-(1+d)r/T)$ is convex.
Indeed $f$ is a nondecreasing convex function, hence a supremum of
affine minorants with nonnegative slopes. After multiplication by
$\lambda$, each such term is convex since $\lambda/T$ is concave.
Also $1/s$ is convex. On an interval of length $w$ with left endpoint
value $T_0$ and slope $T'$, the remaining terms
$\tfrac12\ln T-C/T$ exceed their chord by at most
\[
 (wT'/T_0)^2(1/16+C/(4T_0))
\]
by the second derivative bound. The verifier bisects until the slack
at both endpoints exceeds this error.
It uses $\pi<355/113$ and bounds logarithms after reduction to $[1,2]$,
using odd powers through 23 in the series for twice the inverse
hyperbolic tangent. Each tail is below $10^{-12}$.
All final inequalities are checked with rational arithmetic.

\paragraph{Reproduction.}
Run \texttt{python3 entropy/spectral.py} in \path{anc} with
assertions enabled. The reference lower bounds are those of Section~\ref{sec:finite}.
A detector restricted to fewer columns remains a detector, so every
exclusion also applies to larger widths at the same row count.
The 191 certificates improve 877 of the 1006 reference entries
for dimensions 20 through 1025. The first change is at 72, from
24 to 25. At 1025 the lower bound rises from 211 to 215.
The gains of one, two, three and four landmarks occur in 242, 298,
283 and 54 dimensions, respectively.
\section*{Statements and Declarations}

\noindent\textbf{Funding.} No funding was received for conducting this study.

\smallskip
\noindent\textbf{Competing interests.} The author declares no competing interests.

\smallskip
\noindent\textbf{Data and code availability.} The ancillary files contain the certificates, source code, replay scripts and partition totals. The primary enumeration uses Rust. The Lean files verify selected reductions and explicit witnesses.

\smallskip
\noindent\textbf{Use of AI tools.}
The author used Anthropic Claude, OpenAI Codex and Antigravity
in developing search programs, conducting computational experiments,
checking arguments and revising the manuscript. Codex also assisted
with mathematical derivations and literature searches. Claude suggested
optimizing the matrix-independent test distribution and using ternary
blocks, and assisted in checking the asymptotic calculation. The ancillary files
permit verification of the certificates and reproduction of the
enumerations without access to these tools. The author takes
responsibility for the arguments, computations and references.

\begingroup
\small
\let\originalbibliography\thebibliography
\renewcommand{\thebibliography}[1]{\originalbibliography{#1}\setlength{\itemsep}{1pt}}
\bibliographystyle{plainurl}
\bibliography{references}
\endgroup
\end{document}